\documentclass[journal,twoside,web]{ieeecolor}
\usepackage{jsen}
\usepackage{cite}
\usepackage{amsmath,amssymb,amsfonts}
\usepackage{tabularx}

\usepackage{graphicx}
\usepackage{textcomp}
\usepackage{wrapfig}
\usepackage{physics}
\usepackage{algpseudocode}
\usepackage{algorithm}
\usepackage{etoolbox}
\makeatletter
\@ifundefined{color@begingroup}%
  {\let\color@begingroup\relax
   \let\color@endgroup\relax}{}%
\def\fix@ieeecolor@hbox#1{%
  \hbox{\color@begingroup#1\color@endgroup}}
\patchcmd\@makecaption{\hbox}{\fix@ieeecolor@hbox}{}{\FAILED}
\patchcmd\@makecaption{\hbox}{\fix@ieeecolor@hbox}{}{\FAILED}

\usepackage{xspace}
\usepackage{multirow} %
\usepackage{booktabs}
\newcommand{\fref}[1]{{Figure~\ref{#1}}}
\newcommand{\tref}[1]{{Table~\ref{#1}}}

\usepackage{url}

\newcommand{\ccite}[1]{~{\cite{#1}}}

\newcommand{\Hz}[1]{\SI{#1}{Hz}}

\newcommand{\m}[1]{\SI{#1}{m}}

\usepackage{comment}
\usepackage{siunitx}
\usepackage{gensymb}

\def\BibTeX{{\rm B\kern-.05em{\sc i\kern-.025em b}\kern-.08em
    T\kern-.1667em\lower.7ex\hbox{E}\kern-.125emX}}
\definecolor{abstractbg}{rgb}{0.89804,0.94510,0.83137}
\makeatletter
\patchcmd{\ps@titlepagestyle}{\logoname.eps}{\logoname.png}{}{}
\patchcmd{\ps@titlepagestyle}{\logoname.eps}{\logoname.png}{}{}
\patchcmd{\ps@titlepagestyle}{\logoname.eps}{\logoname.png}{}{}
\patchcmd{\ps@titlepagestyle}{\logoname.eps}{\logoname.png}{}{}
\makeatother

\begin{document}
\title{HeadGaze: Natural Gaze Estimation While Walking From a Single IMU on Earbuds}
\author{Ken Takaki, Mitsuhiro Kamezaki, \IEEEmembership{Member, IEEE}, Takuya Sasatani, \IEEEmembership{Member, IEEE}, Hiroaki Murakami, \IEEEmembership{Member, IEEE}, and Yoshihiro Kawahara, \IEEEmembership{Member, IEEE}
\thanks{\copyright~2026 IEEE. Personal use of this material is permitted. Permission from IEEE must be obtained for all other uses, in any current or future media, including reprinting/republishing this material for advertising or promotional purposes, creating new collective works, for resale or redistribution to servers or lists, or reuse of any copyrighted component of this work in other works.}
\thanks{This is the authors' accepted manuscript of an article published in IEEE Sensors Journal, vol. 26, no. 6, pp. 8849--8863, Mar. 2026, doi: 10.1109/JSEN.2026.3661116.}
\thanks{(Corresponding author: Ken Takaki.)
This research is part of the results of Value Exchange Engineering, a joint research project between R4D, Mercari Inc., and the RIISE. This work was supported by JSPS KAKENHI Grant Number JP25H01135.}
\thanks{Ken Takaki, Mitsuhiro Kamezaki, Takuya Sasatani, Hiroaki Murakami, and Yoshihiro Kawahara are with the Graduate School of Engineering, The University of Tokyo, Tokyo 113-8656, Japan (email: takaki@akg.t.u-tokyo.ac.jp; kamezaki@akg.t.u-tokyo.ac.jp; sasatani@akg.t.u-tokyo.ac.jp; murakami@akg.t.u-tokyo.ac.jp; kawahara@akg.t.u-tokyo.ac.jp).}}

\IEEEtitleabstractindextext{%
\fcolorbox{abstractbg}{abstractbg}{%
\begin{minipage}{\textwidth}%
\begin{wrapfigure}[12]{r}{3in}%
\vspace{-10pt}
\hspace{-10pt}
\includegraphics[width=3in]{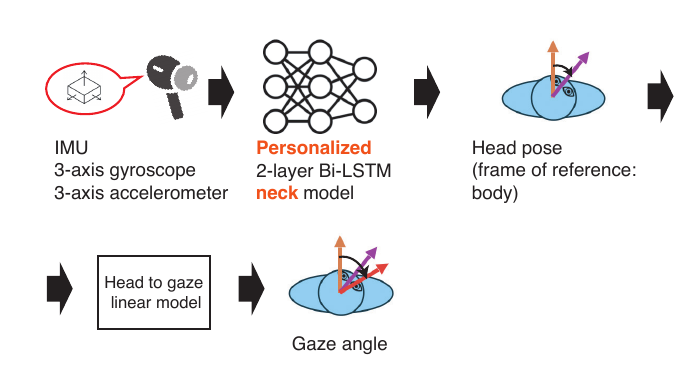}%
\end{wrapfigure}%
\begin{abstract} %
Gaze provides valuable insights into people's interests and can facilitate seamless interaction with computational systems.
However, capturing natural gaze during dynamic motions with compact, low-cost, low-power wearables like earbuds is challenging.
While gaze estimation using IMUs has been explored, it typically requires the user to remain still or relies on additional data such as posture, limiting its use in various scenarios.
In this work, we propose HeadGaze, which estimates gaze also in walking postures only from a single IMU inside an earbud with an LSTM network.
We hypothesized that the acceleration caused by walking can be utilized to estimate the head orientation.
To estimate gaze from head orientation, we obtained the linear head-gaze relationship coefficients.
Our user study, in which participants looked freely in various postures, showed that our method estimated gaze relative to the body with an error of 12.9 degrees in the yaw direction and 10.2 degrees in the pitch direction.
HeadGaze enables gaze estimation using a single IMU inside a wearable device, such as earbuds and smartglasses worn on the head, making gaze interaction techniques available on various devices.
Moreover, our method essentially requires only earbuds and a smartphone for user-specific data collection without requiring special equipment such as eye trackers.

\end{abstract}

\end{minipage}}}

\maketitle

\section{Introduction}
\label{sec:introduction}
\begin{figure}[t]
  \centering
  \includegraphics[width=\linewidth]{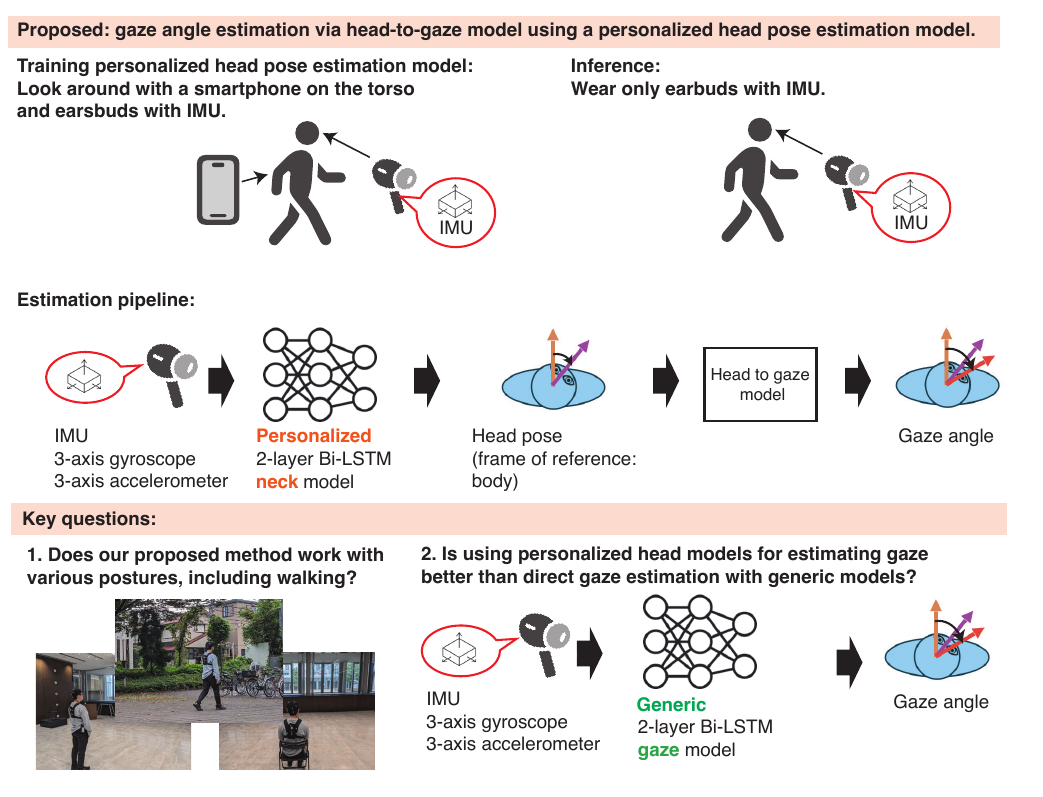}
  \caption{
  The workflow of our proposed method and key questions addressed in this paper.
}
  \label{fig:main_block}
\end{figure}

Gaze estimation is an essential technology in Human-Computer Interaction (HCI), allowing systems to interpret user intent and enrich interactions in daily life. As it provides a unique way to understand where users focus their attention, gaze tracking has become pivotal in fields such as virtual reality (VR) and augmented reality (AR). Beyond these applications, gaze estimation in devices that users can wear continuously --- capturing gaze seamlessly in everyday indoor and outdoor scenarios without imposing a burden --- holds the potential to enable new applications.

Advances in earable technology, such as noise cancellation, voice command recognition, and audio enhancement, have expanded the role of earphones into continuously wearable interfaces that support real-world activities without disrupting daily life. Enabling gaze estimation with earables opens up new possibilities, allowing for practical and unobtrusive gaze tracking that enhances personalized and intuitive user experiences. %
However, wearable gaze tracking requires power-hungry sensors mounted on particular positions around the face; thus, gaze tracking using ultra-small low-power devices such as earbuds remains underexplored.

The predominant methods for gaze estimation rely on camera systems, which pose significant challenges for wearable devices due to their high power consumption\ccite{Li2024-of}.
While alternative low-power approaches such as Electrooculography (EOG)\ccite{Bulling2008-qk, Dhuliawala2016-ky, Favre-Felix2018-qj}, Electroencephalography (EEG)\ccite{Weng2023-uk}, acoustic methods\ccite{Sun2022-fe, Li2024-of}, and photodiode-based techniques\ccite{Li2017-pg, Li2018-gs, Massin2020-zf} have been proposed, these methods often come with substantial constraints regarding sensor placement, can be obtrusive, and may not function effectively in sunlight, presenting numerous challenges for usage in varial real-world scenarios.
To address these issues, a method using a single Inertial Measurement Unit (IMU) mounted on the head has been proposed\ccite{Leelasawassuk2015-ra, Nakashima2015-cl, Choe2023-nc}.
This approach is power-efficient and does not impose restrictions on sensor placement.
While existing methodologies primarily function in static environments, real-world applications face the challenge of adapting to dynamic conditions, particularly accommodating movement such as walking, which constitutes a significant portion of human activity.
Studies have demonstrated the importance of estimating gaze during walking to understand natural human behavior better and to enhance applications such as navigation aids\ccite{Hessels2020-kw, De_Winter2021-ps, Krukar2020-bt}.
A further challenge is the variation in gaze behavior across individuals, necessitating personalized training of gaze estimation models. However, obtaining the required ground-truth data with expensive eye-tracking devices poses a barrier to widespread adoption.

In this paper, we aim to estimate gaze direction using a single IMU on earbuds, enabling model training without the need for eye trackers for each user.
Existing work suggests a significant linear relationship between head pose and gaze direction, using the body as the frame of reference in both vertical and horizontal dimensions.
This relationship holds across different conditions, whether walking or stationary and irrespective of the gaze target movements\ccite{Freedman1997-kw, Fang2015-bh, Yamazoe2019-im}.
Our paper seeks to (i) develop a personalized model for estimating the head pose and (ii) derive the gaze angle from the head pose using a proportionality coefficient (\fref{fig:main_block}).
It is feasible to collect individual data on head pose using devices such as smartphones equipped with IMUs and head-mounted IMUs (e.g., earphones and smart glasses), which have become common.
However, estimating the head pose, especially during movement where both the head and body are in motion, remains challenging.

We address this challenge by introducing data preprocessing techniques, training/inference strategies, and features focusing on the walking motion of humans to estimate the head pose during walking.
As shown in \fref{fig:main_block}, we evaluated the error of our method in different postures: sitting, standing, and walking, demonstrating that the error of head pose estimation during walking is approximately 12.9 degrees, and the gaze angle estimation is around 10.2 degrees in the yaw direction.

We derived from the error distribution that this level of error allows for the development of interfaces such as a 6-direction gaze input system.

Moreover, we compare our method against another practical approach for deploying gaze estimation that does not require every user's gaze training data: direct gaze estimation model with leave-one-participant-out cross-validation.
Further, we measured the proportional coefficients between the gaze and head pose across different postures, providing a detailed discussion of how these coefficients should be derived.
This detailed analysis provides a foundation for improving gaze estimation methods and enhancing their applicability in real-world scenarios, especially for wearable devices.

\section{Related Work}
\label{sec:related_work}
\newcolumntype{L}[1]{>{\raggedright\arraybackslash}p{#1}}
\newcolumntype{C}[1]{>{\centering\arraybackslash}p{#1}}

\begin{table*}[h!]
\scriptsize

\centering

\caption{Summary of Related Work in Gaze and Head Pose Estimation}
\label{tab:related_work}
\begin{tabularx}{\textwidth}{L{2.5cm} L{4cm} L{4cm} L{3cm} L{3cm}}

\textbf{Reference} & \textbf{Objective} & \textbf{Hardware} & \textbf{Method} & \textbf{Input Data} \\
\midrule

\multicolumn{5}{l}{\textit{Environmental Sensor-based Gaze Tracking}} \\

\cite{Funes_Mora2014-la} & Gaze tracking from RGB-D & RGB-D camera & 3D model fitting & RGB-D image \\

\cite{Zhang2015-hr} & Gaze tracking from laptop camera & RGB camera & Face landmark detection and CNN & RGB image \\

\cite{Wood2014-or, Valliappan2020-ii} & Mobile device gaze tracking & Smartphone/tablet cameras & Model fitting \& neural networks & RGB image \\

\cite{Arakawa2022-hc} & Mobile device gaze tracking & Smartphone depth camera & CNN & RGB-D image \\

\cite{Dias2020-ke, Nonaka2022-xg} & Gaze from body posture & Surveillance cameras & LSTM, Gated units & RGB image \\

\cite{Satriawan2023-il} & 150ms gaze future prediction & VR headset & CNN, RNN, MLP & IMU motion data \\

\midrule
\multicolumn{5}{l}{\textit{Wearable-based Gaze Tracking}} \\

\cite{Mayberry2014-sl, Lanata2015-tn, Kassner2014-be, Cho2012-qi, Ahuja2018-rt} & Wearable eye tracking & Head-worn camera & Pupil detection & RGB image \\

\cite{Li2013-xo} & Egocentric gaze prediction & Head-worn camera & Random forest & RGB image \\

\cite{Emery2021-hq} & Track gaze inside VR without using cameras & VR headset & Regression tree & Head \& hand pose, scene image \\

\cite{Thakur2021-pi} & Gaze tracking from egocentric image and IMU & IMU + ego camera & Bi-directional LSTM & IMU + RGB image \\

\cite{Yamazoe2023-cw} & Gaze tracking from head and body pose & VR headset & GRU & Head and body pose trajectory data \\

\cite{Li2017-pg, Li2018-gs, Massin2020-zf} & Low-power optical gaze tracking & Photodiodes & Regression tree, analytic model & Light reflection \\

\cite{Bulling2008-qk, Dhuliawala2016-ky, Favre-Felix2018-qj} & EOG-based gaze tracking & Electrodes on glasses & Adaptive filters & EOG signals \\

\cite{Weng2023-uk} & EEG-based gaze tracking & EEG sensors & CNN, self-attention & EEG patterns \\

\cite{Li2024-of} & Acoustic gaze tracking & 2 speakers, 8 mics on glasses & ResNet & Sound echoes \\

\cite{Sun2022-fe} & Ultrasonic gaze tracking & Piezoelectric ultrasonic transducer array & Time-of-flight & Ultrasonic signals \\

\midrule
\multicolumn{5}{l}{\textit{Body/Head Pose Tracking}} \\

\cite{Huang2018-dn, Yi2021-bt, Xu2024-yn} & Full body motion capture & 6 IMUs (body+head) & Bi-directional RNN & 6 IMU signals \\

\cite{Mollyn2023-gt} & Full body motion capture with a flexible number of IMU & 1-5 IMUs & Bi-directional LSTM & Data from 1-5 IMUs \\

\cite{Yi2023-rc} & Body motion capture with visual SLAM & 6 IMUs + RGB camera & Visual-inertial fusion & IMU + visual SLAM \\

\cite{Chen2021-df} & Head pose tracking + facial expression tracking & Neck-mounted IR camera & ResNet & IR images \\

\cite{Mahmud2023-cm} & Upper body pose estimation & Speakers/mics on glasses & Cross-modal learning & Sound echoes \\

\cite{Jiang2021-uf} & Head motion classification & Thread strain sensors & SVM, KNN classifiers & Impedance measurements\\

\midrule
\multicolumn{5}{l}{\textit{IMU-based Gaze Estimation}} \\

\cite{Upenik2017-iy, Sitzmann2018-fr} & Generating heatmap of visual saliency in static conditions & VR headset IMU & Heatmap generation & VR rotation data \\

\cite{Leelasawassuk2015-ra, Nakashima2015-cl} & Gaze estimation in static conditions & Single Head-mounted IMU & Regression, saliency mapping & IMU \\

\cite{Choe2023-nc} & Classify gaze zones while driver seating & Single Head-mounted IMU & CNN, LSTM, MLP, Random forest & IMU \\

\textbf{Our work} & Gaze estimation in \textbf{dynamic} conditions & Single Head-mounted IMU & Bi-directional LSTM & IMU \\

\end{tabularx}
\end{table*}

\begin{table*}[htbp]
\centering
\scriptsize

\caption{Qualitative Comparison of Various Sensing Modalities for Gaze Tracking}
\label{tab:modality_comparison}
\begin{tabular}{l c c c c c c c}

\textbf{Modality} &
\textbf{\begin{tabular}{@{}c@{}}Dataset size for calibration\end{tabular}} &
\textbf{Wearable} &
\textbf{\begin{tabular}{@{}c@{}}Computational complexity\end{tabular}} &
\textbf{\begin{tabular}{@{}c@{}}Low power\end{tabular}} &
\textbf{\begin{tabular}{@{}c@{}}Robust to sunlight\end{tabular}} &
\textbf{\begin{tabular}{@{}c@{}}Number of sensors\end{tabular}} \\  %
\midrule

Camera-based &
\begin{tabular}{@{}c@{}}calibration-free~\cite{Arakawa2022-hc}\end{tabular} &
\checkmark &
\begin{tabular}{@{}c@{}}High (image processing)\end{tabular} &
-- &
-- &
1 \\

Photodiode-based &
\begin{tabular}{@{}c@{}}single shot per use~\cite{Massin2020-zf}\end{tabular} &
\checkmark &
\begin{tabular}{@{}c@{}}Low (analytic model)\end{tabular} &
\checkmark &
-- &
3 \cite{Massin2020-zf} \\%

Acoustic-based &
\begin{tabular}{@{}c@{}}once for 6 minutes~\cite{Li2024-of}\end{tabular} &
\checkmark &
\begin{tabular}{@{}c@{}}High (neural networks)\end{tabular} &
\checkmark &
\checkmark &
4 \cite{Li2024-of}\\%

EEG-based &
\begin{tabular}{@{}c@{}}calibration-free~\cite{Weng2023-uk}\end{tabular} &
\begin{tabular}{@{}c@{}}requires EEG cap\end{tabular} &
\begin{tabular}{@{}c@{}}High (neural networks)\end{tabular} &
\checkmark &
\checkmark &
128 \cite{Weng2023-uk}\\%

EOG-based &
\begin{tabular}{@{}c@{}}single shot per use~\cite{Bulling2008-qk}\end{tabular} &
\checkmark &
\begin{tabular}{@{}c@{}}Low (adaptive filters)\end{tabular} &
\checkmark &
\checkmark &
2 \cite{Bulling2008-qk}\\%

\textbf{IMU-based} &
\begin{tabular}{@{}c@{}}\textbf{once for 3 minutes}~\textbf{(this work)}\end{tabular} &
\checkmark &
\begin{tabular}{@{}c@{}}High (neural networks)\end{tabular} &
\checkmark &
\checkmark &
\textbf{1 (this work)}\\%

\end{tabular}
\end{table*}

\subsection{Physiology of Eye and Head Movements}

The coordination between eye and head movements during gaze shifts is a complex process involving the interaction of neural and muscular components \ccite{Goossens1997-kv, Freedman2008-hs}. While both eyes and head participate in redirecting gaze, their contributions can vary based on factors such as the amplitude of the gaze shift and individual differences \ccite{Proudlock2007-ra}. The oculomotor range of humans is approximately $\pm$40 degrees along the yaw direction and slightly smaller along the pitch direction \ccite{Freedman2008-hs}.

For small gaze shifts (approximately 10-15°), there is minimal head movement, and the shift predominantly relies on ocular movement.
In contrast, larger gaze shifts involve more substantial head contributions to maintain the eyes within a comfortable range for future movements \ccite{Proudlock2007-ra, Goossens1997-kv}.
Typically, eye movements precede head movements by a few hundred milliseconds, allowing for quick foveal repositioning followed by head movements that maintain the gaze \ccite{Proudlock2007-ra}.
Individuals also exhibit significant variability in head movement propensity; some rely more on head movements while others use their eyes more \ccite{Fuller1992-yc}.

This study focuses on estimating gaze for applications, such as estimating the user's interest in everyday life. Therefore, we do not model the transient responses of gaze shifts. We aim to estimate gaze angle from head pose by leveraging the generally linear relationship between head pose and gaze angle during stationary conditions \ccite{Fang2015-bh} and while walking \ccite{Yamazoe2019-im}.

\subsection{Gaze Tracking using Environmental Sensors}
\label{ssec:gazetrack_external}
Predominant methods of gaze estimation involve capturing the user's face or eyes using installed cameras, such as webcams, and analyzing the imagery to infer gaze direction.
Research efforts have created datasets using RGB and depth cameras to facilitate gaze estimation \cite{Funes_Mora2014-la, Zhang2015-hr}. Further, studies have demonstrated gaze estimation using mobile devices through RGB images \cite{Wood2014-or, Valliappan2020-ii} and depth images \cite{Funes_Mora2014-la, Arakawa2022-hc}.
Commercial products like Tobii Pro Spark exemplify the commercialization of installed camera-based gaze tracking \cite{Tobii-AB2022-dz}.

Recent advancements propose gaze estimation techniques derived from body images that capture head and body postures, even when the user's face is not visible to the camera \cite{Dias2020-ke, Nonaka2022-xg}.
These approaches exploit the proportional relationship between head pose and gaze to estimate gaze direction \cite{Freedman1997-kw, Ba2009-of, Fang2015-bh, Yamazoe2019-im, Nagai2022-qb}.
It is known that this proportional coefficient, while independent of the object being observed, varies among individuals.
If predefined per participant, this coefficient allows for estimation of gaze direction from the head pose\cite{Freedman1997-kw}.
Additionally, incorporating head angular velocity and acceleration data has enabled predictive gaze estimation up to 150 milliseconds into the future \cite{Satriawan2023-il}.
However, these methods involve the use of cameras, which require significant power consumption for capturing and processing signals (e.g., Tobii Pro Glasses 3 consumes around 7 W\ccite{Tobii-AB2023-xr}), making them challenging to implement in wearable devices due to their substantial energy demands.

\subsection{Gaze Tracking on Wearables}
Wearable devices for gaze tracking predominantly utilize camera-based methods.
Initiatives using wearable cameras to capture the eye include \cite{Mayberry2014-sl, Lanata2015-tn, Kassner2014-be, Cho2012-qi, Ahuja2018-rt} and have led to commercial eye-tracking glasses such as Tobii Pro Glasses 3 and Pupil Invisible \cite{Tobii-AB2023-xr, Pupil-Labs-GmbH2024-al}.
These products facilitate interactive applications \cite{Ahn2019-ut, Kong2021-yw, Ma2023-cb}, health monitoring \cite{Vidal2012-nu, Li2020-gh}, and architecture~\cite{Favre-Felix2018-qj, Hladek2019-jk}.

Alternative research has explored estimating gaze using egocentric cameras by analyzing head movements and hand positions \cite{Li2013-xo}. Other studies used scene imagery for gaze estimation \cite{Emery2021-hq} and combined IMUs with egocentric cameras for improved accuracy \cite{Thakur2021-pi}.
Moreover, explicit measurement of the head pose through egocentric cameras has been proposed to estimate gaze \cite{Yamazoe2023-cw}.

Despite their accuracy, these camera-based methods are power-intensive, making them unsuitable for everyday use.
Optical methods utilizing photodiodes attempt to balance accuracy with lower power consumption \cite{Li2017-pg, Li2018-gs, Massin2020-zf}, although performance can be limited under direct sunlight.

Other sensing methods such as EOG\ccite{Bulling2008-qk, Dhuliawala2016-ky, Favre-Felix2018-qj}, EEG\ccite{Weng2023-uk} have been explored.
Recently, acoustic sensing has been used to estimate gaze; two speakers and eight microphones on the glasses frame\ccite{Li2024-of} and ultrasonic transducer arrays\ccite{Sun2022-fe} were used.
These methods have low power consumption; however, they require multichannel sensing on the face or the head with strict placement requirements, imposing design restrictions for wearables.

In summary, while various methods for wearable gaze tracking, such as camera-based systems and sensory alternatives like EOG and acoustic sensing, offer unique advantages, each has limitations in accuracy, power consumption, and practical usability.

\subsection{Gaze Estimation using IMUs}
Gaze tracking with wearables often requires excessive power or complex sensor placements, posing design challenges.
IMUs, capable of capturing head motion with low energy consumption (e.g., 1.2 mW for a typical IMU sensor\ccite{Bosch-Sensortec-GmbH2024-cl}) without stringent placement requirements, offer a viable solution.
These sensors, typically incorporated in wearables for activity tracking, are increasingly used for gaze estimation in human-computer interaction contexts.

Estimating visual attention positions using head-mounted IMUs has shown effectiveness in static conditions \cite{Leelasawassuk2015-ra, Nakashima2015-cl} and simulated driving environments \cite{Choe2023-nc}.
Although these methods hold promise, they are primarily constrained to scenarios with little to no translational motion, limiting their applicability in mobile settings.
Furthermore, these studies require training personalized models, necessitating the collection of ground truth data for each user's gaze.
Accurately measuring gaze in mobile scenarios often demands the use of expensive eye-tracking equipment such as Tobii Pro Glasses 3, which can cost over \$10,000.
Thus, distributing eye trackers to all users and personalizing models is impractical and costly, posing significant barriers to the widespread deployment and personalization of gaze tracking technologies in mobile scenarios.

In contrast, this study tackles the challenges of using IMUs for gaze estimation in dynamic conditions, such as while walking.

\subsection{Tracking Body Pose with a Few IMUs}
On the other hand, devices such as smartphones and earphones often come equipped with IMUs, making it feasible to utilize these user-owned devices to collect individual-specific learning data by wearing them. By constructing models that estimate the body pose for each user, as introduced in Section~\ref{ssec:gazetrack_external}, it's possible to determine gaze direction simply by applying a proportional coefficient to the body posture. Thus, personalized gaze estimation can be achieved. Therefore, this section introduces methods for estimating body posture using a few IMUs.

Tracking body pose using a few IMUs on the body with a data-driven approach has been extensively studied.
Deep Intertial Poser used six IMUs on the body, including the head and torso, to recover the full body pose\ccite{Huang2018-dn}.
A large-scale dataset of human motions with IMU data synthesized enabled a full-body pose recovery with a limited amount of training data.
TransPose enhanced the accuracy under challenging conditions with a multi-stage network that estimates leaf-to-full joint positions\ccite{Yi2021-bt}, and EgoLocate further improved accuracy by monocular camera fusion\ccite{Yi2023-rc}.

These approaches require IMUs both on the body and the head to estimate the body's posture.
To enable body pose recovery with less and a flexible number (one to five) of sensors, IMUPoser employed a masking layer\ccite{Mollyn2023-gt}.
This work found full body pose recovery possible with a single IMU on a headphone.
MobilePoser \cite{Xu2024-yn}, by leveraging a multi-stage approach that combines data-driven learning and physics-based optimization, achieved an even higher pose estimation accuracy. However, the paper does not evaluate their performance specifically in terms of head orientation relative to the body. In this paper, we compare the error of head pose estimation with the proposed method, demonstrating that our proposed approach more accurately estimates the head pose.

\subsection{Tracking Head Pose}
Sensing techniques that estimate the head pose with the body as a frame of reference have been proposed, which do not require sensors on both the body and the head.
NeckFace tracked facial expressions, including head orientation, with a neck-mounted camera\ccite{Chen2021-df}.
PoseSonic used a pair of speakers and microphones on the side frames of the glasses to track the upper body pose\ccite{Mahmud2023-cm}.
Flexible strain sensing threads attached across the neck with an `X' shape were proposed to estimate the head orientation\ccite{Jiang2021-uf}.
However, these methods also require specific sensor placements, imposing design restrictions on wearable devices.

In this study, we propose a method for estimating the gaze angle by utilizing a single IMU fixed to the head.
This approach leverages the advantages of low power consumption, small sensor size, and minimal constraints on mounting positions. The method involves estimating the head pose based solely on the data from the IMU and then calculating the gaze angle by applying a proportional coefficient to the estimated head pose.
This technique allows for efficient and unobtrusive gaze tracking in a variety of settings.

We summarize the related work for gaze estimation in \tref{tab:related_work} and show the qualitative comparison of various sensing modalities for gaze estimation in \tref{tab:modality_comparison}.
As shown in \tref{tab:related_work}, previous studies have focused on estimating head pose using multiple IMUs without cameras, or estimating gaze from IMUs while the user is stationary.
In contrast, our study is the first to estimate gaze using a single IMU while the user is in motion (walking).
Furthermore, as indicated in \tref{tab:modality_comparison}, although IMU-based methods have the disadvantage of higher computational complexity, they offer several advantages: they require only a single calibration, are wearable, have low power consumption, are robust against sunlight, and require only a single sensor.

\section{Implementation}
\label{sec:implementation}

Our objective is to estimate the gaze direction relative to the body, $\vb*{g}_B$---the appropriate reference frame for spatial selection during locomotion~\cite{Zhou2020-jc}---using only a single IMU attached to the head, even under dynamic conditions.
Typically, determining the head's pose relative to the body, $\vb*{H}_B$, is crucial for this task but requires IMUs on both the body and head. Using only a head-mounted IMU makes this direct measurement impossible due to the lack of a body reference frame.

Our approach is based on the kinematic relationship $\vb*{g}_B = \vb*{H}_B + \vb*{g}_H$, where $\vb*{g}_H$ is the gaze direction relative to the head. This formula breaks the problem into two distinct challenges: estimating the head's pose ($\vb*{H}_B$) and determining the gaze vector from the head ($\vb*{g}_H$).

To solve the first challenge, we implement a machine learning model that leverages features of human motion to estimate $\vb*{H}_B$ from the single head-mounted IMU. For the second part, we approximate $\vb*{g}_H$ by applying a predetermined proportional coefficient that models the typical relationship between head and gaze angles.
By combining the ML-estimated head pose with this gaze model, our method calculates the final gaze direction $\vb*{g}_B$. This strategy ensures effective gaze tracking with minimal hardware, making it feasible for devices such as earphone-mounted IMUs.

\subsection{IMU Preprocessing (Pr)}
\label{ssec:processing}
This section outlines the IMU preprocessing used in our study to estimate $H_B$ from IMU data, as outlined in Algorithm \ref{alg:imu-preprocessing}.
These processing steps aim to enhance model performance by refining the input data and adapting to various conditions.
We will evaluate and compare these methodologies in Section \ref{ssec:headposeestimation} and further discuss in Section \ref{ssec:effects_of_processing}, focusing on their effectiveness under different conditions.

\subsubsection*{Alignment with gravity} In addition to the original model, to ensure the robustness of all models to variations in the roll and pitch angles of the head, a standard preprocess was applied across all models where the IMU's z-axis was aligned with the direction of gravitational acceleration, as described by Windau and Itti\ccite{Windau2016-je}.
Specifically, the inverse rotation matrix corresponding to roll and pitch angles from the AirPods was applied to both the acceleration and angular velocity vectors. Refer to the literature for detailed methodologies\ccite{Windau2016-je}.

\subsubsection*{Peak ratio integration}
The Peak Ratio is a feature for estimating walking direction using an IMU mounted on the head\ccite{Windau2016-je} that was proposed in the Pedestrian Dead-Reckoning (PDR) field.
This technique observes the body's sway caused by steps in the forward and backward directions of walking, as well as the lateral sway during walking, which are manifested in the x and y directional components of acceleration, where the z-axis faces the ground.
The procedure consists of DC-cutting the x and y acceleration components over a frame (spanning 2 seconds), followed by a Fast Fourier Transform (FFT).
The ratio of peak values in the frequency domain for the x and y directions determines the Peak Ratio. Additionally, to eliminate the persistent components of gravity, the z-direction acceleration is also DC-cut within the same frame.

\subsubsection*{Frequency filtering}
Finally, a low-pass filter with a cutoff frequency of \Hz{1.5625} was applied to the acceleration components in the x, y, and z directions that were high enough to capture typical walking frequencies components\ccite{Pachi2005-cd}, and a \Hz{6.25} low-pass filter was used for the angular velocity components in the x, y, and z directions to capture the fastest head rotations\ccite{Chen2019-in}.
These filters were intended to prevent the model from being overfitted due to the high-frequency components unrelated to walking or head movements.

\begin{algorithm}[t]
\footnotesize
  \caption{IMU Preprocessing (Pr)}
  \label{alg:imu-preprocessing}
  \begin{algorithmic}[1]
  \Require A window ($N$ samples) of raw IMU data containing acceleration $\mathbf{a}(t) = [a_x(t), a_y(t), a_z(t)]$ and angular velocity $\boldsymbol{\omega}(t) = [\omega_x(t), \omega_y(t), \omega_z(t)]$ for $t=1, \dots, N$.
  \Ensure Preprocessed IMU feature $\mathbf{F}$ for model input.

  \State \textbf{Step 1: Gravity Alignment}
  \State Compute rotation matrix $\mathbf{R}^{-1}(\phi, \theta)$ from roll and pitch for each time step.
  \State $\mathbf{a} \gets \mathbf{R}^{-1} \cdot \mathbf{a}$, $\boldsymbol{\omega} \gets \mathbf{R}^{-1} \cdot \boldsymbol{\omega}$

  \State \textbf{Step 2: Peak Ratio Calculation}
    \State $\tilde{a}_x \gets \text{DCcut}(\mathbf{a}_x)$, $\tilde{a}_y \gets \text{DCcut}(\mathbf{a}_y)$, $\mathbf{a}_z \gets \text{DCcut}(\mathbf{a}_z)$
    \State $A_x \gets \text{FFT}(\tilde{a}_x)$, $A_y \gets \text{FFT}(\tilde{a}_y)$
    \State $P_x \gets \max(|A_x|)$, $P_y \gets \max(|A_y|)$
    \State $P \gets P_y / P_x$

  \State \textbf{Step 3: Filtering with Low Pass Filters (LPF)}
  \State $\mathbf{a}_{filtered} \gets \text{LPF}_{acc}(\mathbf{a})$, $\boldsymbol{\omega}_{filtered} \gets \text{LPF}_{\omega}(\boldsymbol{\omega})$

  \State \textbf{Step 4: Feature Vector Construction}
  \State $\mathbf{F} \gets [\mathbf{a}_{filtered}, \boldsymbol{\omega}_{filtered}, \text{repeat}(P, N)]$

  \State \Return $\mathbf{F}$
  \end{algorithmic}
\end{algorithm}

\subsection{Model Architecture}
\begin{figure}[t]
  \centering
  \includegraphics[width=\linewidth]{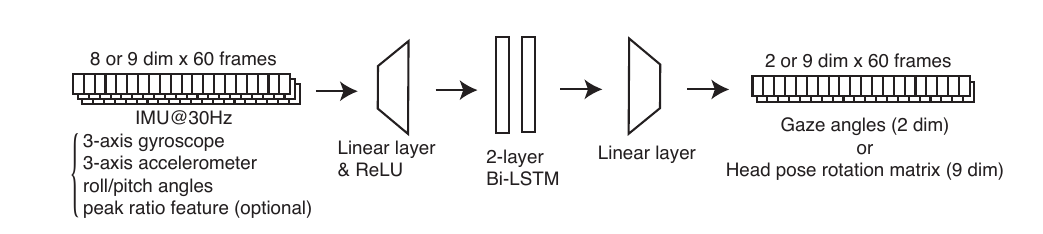}
  \caption{The model architecture of the estimation neural network used in this work.}
  \label{fig:arch}
\end{figure}
\fref{fig:arch} shows the model architecture of the neural network used in this work.
The input vector, comprising acceleration and angular velocities in x, y, and z directions, along with roll and pitch angles, forms an 8-dimensional input or a 9-dimensional input when including the feature with IMU preprocessing.
Each frame fed into the model consisted of 60 samples (2.4 seconds for \Hz{25} sample rate).
These inputs undergo an initial transformation via a dropout and a linear layer activated by the ReLU function\ccite{Nair2010-ng}, projecting them into a 200-dimensional embedding space.
Subsequently, these embeddings are processed by a bidirectional Long Short-Term Memory (LSTM), inspired by previous work\ccite{Huang2018-dn, Yi2021-bt, Mollyn2023-gt}, consisting of two layers with 200 hidden units each.
This LSTM setup allows for capturing temporal dynamics from both forward and backward directions, enhancing the model's ability to glean insights from sequences.
Finally, the outputs from the LSTM are passed through another linear layer, which produces either nine parameters to represent a rotation matrix for head pose ($H_B$) or two parameters for gaze angles ($\vb*{g}_H$).
In total, our model has 1.61 M trainable parameters.

In the following sections, we study the effect of various hyperparameters, sensor sampling frequency, and comparison against previous methods based on the IMUPoser\ccite{Mollyn2023-gt} and DIP-IMU\ccite{Huang2018-dn} datasets.
Such datasets are IMU-based motion capture datasets that offer a variety of poses and activities involving movements of the upper body and lower body, interaction with everyday objects, gymnastics movements, and locomotion.
Moreover, these datasets have been used for evaluating IMU-based pose estimation work that enables direct comparison of the methods\ccite{Huang2018-dn, Mollyn2023-gt, Xu2024-yn}.
$H_B$ was calculated as the relative pose between the spine3 and head joints of the SMPL model\cite{Pavlakos2019-vq}.

\begin{algorithm}[t]
\footnotesize
  \caption{Gyroscope peak-based inference (Pe)}
  \label{alg:inference-enhancement}
  \begin{algorithmic}[1]
  \Require IMU stream $\mathcal{D}$, thresholds for peak height $\tau$ and distance $\delta$, window size $W$, M that outputs poses from IMU data, linear interpolation function LERP.
  \Ensure Enhanced head pose estimation $H'_B$.

  \State \textbf{Step 1: Peak Detection}
  \State $\mathcal{P} \gets \text{FindPeaks}(|\boldsymbol{\omega}(t)| \text{ from } \mathcal{D}, \text{height}{>}\tau, \text{distance}{>}\delta)$.

  \State \textbf{Step 2: Peak-Window Inference}
  \State Pose estimates at peaks: $\mathcal{H} \gets \{ \text{M}(\mathcal{W}_i(\mathcal{D})) \mid t_i \in \mathcal{P} \}$, where $\mathcal{W}_i$ is a window of size $W$ centered at $t_i$.

  \State \textbf{Step 3: Interpolation and Output Construction}
  \State Construct $H'_B(t)$ by interpolating between consecutive poses in $\mathcal{H}$. For $t \in [t_i, t_{i+1}]$:
$$ H'_B(t) = \text{LERP}\left(H_B(t_i), H_B(t_{i+1}), \frac{t - t_i}{t_{i+1} - t_i}\right) $$

  \State \Return $H'_B$
  \end{algorithmic}
\end{algorithm}
\subsubsection{Hyperparameter selection}

\begin{table*}[t]
\scriptsize
\centering
\caption{The impact of hyperparameters on the head pose estimation error of the proposed model evaluated with the DIP-IMU \cite{Huang2018-dn} and IMUPoser \cite{Mollyn2023-gt} dataset.
}

\label{tab:abltation_study}
\begin{tabular}{lrrrrr|rrrr|rr}
\textbf{Metrics} & \multicolumn{1}{l}{} & \multicolumn{1}{l}{} & \multicolumn{1}{l}{} & \multicolumn{1}{l}{} & \multicolumn{1}{l|}{} & \multicolumn{2}{c}{Yaw Error (deg)} & \multicolumn{2}{c|}{Pitch Error (deg)} & \# Param & MACs\\
\textbf{Dataset} & \multicolumn{1}{l}{} & \multicolumn{1}{l}{} & \multicolumn{1}{l}{} & \multicolumn{1}{l}{} & \multicolumn{1}{l|}{} & DIP-IMU & IMUPoser & DIP-IMU & IMUPoser &  & \\
\textbf{Hyperparams} & Win. Size & \# Units & \# Layers & p & BiLSTM &  &  &  &  &  & \\ \hline
\textbf{Base} & 60 & 200 & 2 & 0.2 & yes & 5.62 & 4.64 & 4.94 & 4.56 & 1.61M & 97.1M\\
 & 30 &  &  &  &  & 9.15 & 7.35 & 8.00 & 6.73 & 1.61M & 48.5M\\
 & 120 &  &  &  &  & 4.10 & \textbf{3.74} & 4.14 & 3.79 & 1.61M & 194M\\
 &  & 50 &  &  &  & 9.75 & 11.96 & 9.38 & 11.38 & 0.1M & 6.27M\\
 &  & 100 &  &  &  & 7.86 & 6.53 & 7.31 & 6.35 & 0.41M & 24.5M\\
 &  & 400 &  &  &  & \textbf{3.73} & 4.05 & \textbf{3.47} & \textbf{3.35} & 6.42M & 386M\\
 &  &  & 1 &  &  & 10.56 & 10.17 & 10.16 & 10.83 & 0.65M & 39.1M\\
 &  &  & 3 &  &  & 4.44 & 3.79 & 4.02 & 3.59 & 2.58M & 155M\\
 &  &  &  & 0 &  & 6.29 & 4.84 & 5.74 & 4.92 & 1.61M & 97.1M\\
 &  &  &  &  & no & 5.58 & 5.70 & 5.71 & 5.19 & 0.65M & 39.0M\\  \hline
\textbf{Center Bias} & \multicolumn{1}{c}{-} & \multicolumn{1}{c}{-} & \multicolumn{1}{c}{-} & \multicolumn{1}{c}{-} & \multicolumn{1}{c|}{-} & 12.14 & 16.69 & 14.65 & 17.88 & \multicolumn{1}{c}{-} &  \multicolumn{1}{c}{-}

\end{tabular}
\end{table*}

The hyperparameters include window size, which refers to the size of the data input during training; number of units, which denotes the number of units in the LSTM hidden layers; number of layers in the LSTM; dropout probability (p); and whether the model uses a BiLSTM structure. We evaluate how these parameters affect estimation error, the number of trainable parameters, and the number of multiply-accumulate operations (MACs).
The results are summarized in \tref{tab:abltation_study}.
Due to MobilePoser utilizing multiple LSTMs with different parameters, specific parameters are not displayed.
For the datasets, we used those from DIP-IMU \cite{Huang2018-dn} and IMUPoser \cite{Mollyn2023-gt}.
In evaluating the proposed method presented in this paper using these datasets, we applied IMU Preprocessing (Pr) to the inputs.

First, we observed that reducing the window size increases error significantly.
While increasing the number of units or layers in LSTM contributes to less error, it also substantially increases the parameter and MAC count.
Adding dropout leads to a slight improvement in error without changing the number of parameters.
Employing a BiLSTM architecture generally decreases error; however, since the parameter count is reduced to less than half, opting for a unidirectional LSTM may be a viable choice for a more lightweight model.
Considering the trade-offs between error and the number of parameters, the hyperparameter choices for the base model can be deemed appropriate.
We further use this base model in our evaluation.

\subsubsection{Effects of different sampling rates}
\begin{table*}[t]
\scriptsize
\caption{Comparison of models with different sampling rates on the DIP-IMU \cite{Huang2018-dn} and IMUPoser \cite{Mollyn2023-gt} dataset.}
\centering
\label{tab:samplingrate_compare}
\begin{tabular}{l|rrrr|rr}
Metrics & \multicolumn{2}{c}{Yaw Error (deg)} & \multicolumn{2}{c|}{Pitch Error (deg)} & \# Param & MACs \\
Dataset & DIP-IMU\ccite{Huang2018-dn} & IMUPoser\ccite{Mollyn2023-gt} & DIP-IMU\cite{Huang2018-dn} & IMUPoser\ccite{Mollyn2023-gt} & & \\
\hline
Sampling Rate 5 Hz & 15.89 & 12.03 & 16.33 & 15.66 & 1.61M & 19.4M \\
Sampling Rate 15 Hz & 6.54 & 5.11 & 6.21 & 5.55 & 1.61M & 58.3M \\
Sampling Rate 25 Hz & \textbf{5.62} & \textbf{4.64} & \textbf{4.94} & \textbf{4.56} & 1.61M & 97.1M \\
\end{tabular}
\end{table*}

In this section, we investigate the impact of sampling rate on the estimation error of $H_B$.
From the previous section, we found that increasing the window size at a constant sampling rate reduces the error. Thus, to specifically examine the influence of the sampling rate, we adjusted the window length to maintain a constant time window of 2.4 seconds. The window lengths were set to 12, 36, and 60, corresponding to sampling rates of \Hz{5}, \Hz{15}, and \Hz{25}, respectively.
\tref{tab:samplingrate_compare} presents the estimation error of $H_B$, along with the number of parameters and MACs, at sampling rates of \Hz{5}, \Hz{15}, and \Hz{25}. Notably, the maximum sampling rate for the IMU used in the headphones was \Hz{25}.

The results indicate that reducing the sampling rate leads to an increase in error.
However, using a sampling rate of \Hz{15}, the computational demand is halved while the error increase is limited to approximately 1 degree.
Therefore, the sampling rate should be selected according to the application requirements, balancing error and computational efficiency.

\subsection{Training and Inference Strategies}
\label{ssec:train_techniques}
In this study, we collected data comprising gaze and head pose measurements as described in Section \ref{ssec:equipment}. Our dataset can be organized into sessions based on the observed postures, specifically sitting, standing, and walking. Since the focus of our study was on observing objects, the dataset does not include movements that are more active than walking. Conversely, datasets such as IMUPoser and DIP-IMU are designed to estimate posture across various activities, mixing different postures within a single session and incorporating dynamic, exercise-like movements.
To leverage the unique characteristics of our dataset, we employed the following strategies during training and inference.

\subsubsection*{Training posture-specific models (Po)}

Our dataset contained independent postures without mixing different postures within a single session.
Therefore, we could train models tailored to specific postures (sit, stand, and walk) to decrease error by leveraging the distinct acceleration patterns associated with each posture.
By training and testing models on separate stationary (sit, stand) and dynamic (walk) datasets, we achieve more efficient and accurate estimations.
Classification of stationary and dynamic conditions is feasible and allows for appropriate model selection during practical deployment\ccite{Hou2020-sm,Apple2024-wu}.

\subsubsection*{Inference enhancement based on peaks in gyroscope values (Pe)}
To decrease error when users are relatively inactive, we perform inference only at gyroscope value peaks, as outlined in Algorithm \ref{alg:inference-enhancement}.
The peaks are identified when gyroscope readings exceed a predetermined threshold of $\tau=0.08 $~rad/s, with successive peaks occurring more than $\delta=1$ second apart, as determined during preliminary experiments. The 2 seconds of IMU data centered around each peak are used for inference. During periods without significant gyroscope activity, when head movement is minimal, values are interpolated linearly between the last and next direction estimations. This approach proves particularly effective in stationary settings, such as sitting or standing, where minimal head movement could otherwise result in erratic outputs due to insufficient angular velocity and acceleration data.

\section{Experiments}
\label{sec:experiments}

\subsection{Equipment for Head Pose and Gaze Data Collection}
\label{ssec:equipment}
\begin{figure}[t]
  \centering
  \includegraphics[width=0.5\linewidth]{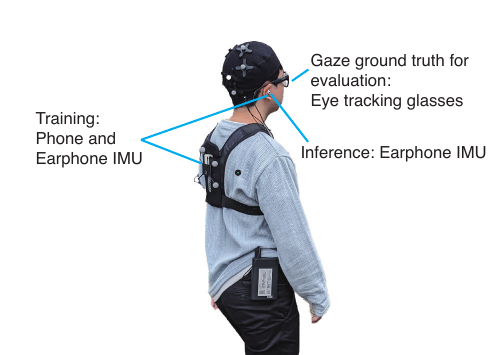}
  \caption{Sensors used in this experiment. The figure shows which sensors are used in the corresponding experiments. Although markers for optical motion tracking were worn by the participants, they were not used in this study.} %
  \label{fig:equipment}
\end{figure}

As shown in \fref{fig:equipment}, participants wore smartphones, earphones with IMU to collect ground truth head pose data ($H_B$), IMU data used for inference, and glasses eye trackers to collect ground truth gaze data ($\vb*{g}_H$).
Both data will also be used to analyze the relationship between the $H_B$ and $\vb*{g}_H$.

\subsubsection{Data collection apparatus.}

\begin{figure}[t]
  \centering
  \includegraphics[width=0.8\linewidth]{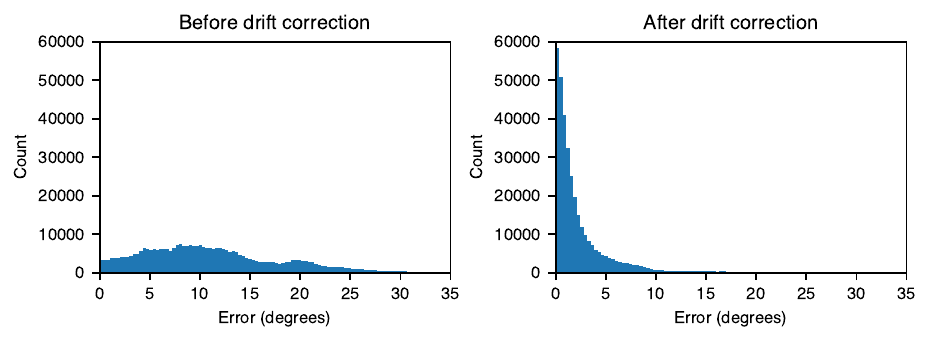}
  \caption{The distribution of the head pose error in the yaw direction before and after linear drift correction.} %
  \label{fig:drift_correction}
\end{figure}

$H_B$, along with accelerometer and gyroscope data, was collected at a rate of 25 Hz using second-generation Apple AirPods Pro worn on the right ear and at 100 Hz with an iPhone 11 Pro secured to the participant's back.
Since 25 Hz is the maximum sampling rate for AirPods Pro, data from the iPhone were resampled to 25 Hz.
Participants wore vests with a pocket designed to securely hold the iPhone, ensuring it stayed fixed on their backs.

We would like to emphasize that while the phone must be initially fixed on the back to ensure robust body orientation, this setup is required only once during the first use for each user, thereby avoiding any significant deployment barriers.
Additionally, placing the smartphone in a chest pocket of clothing could also stabilize body orientation measurements, potentially reducing deployment barriers even more.

Furthermore, while integrating multiple IMUs on the head (such as by using IMUs in both earbuds) may not provide unique information, it could potentially reduce sensor noise \cite{Huang2023-jm} and thereby decrease the system's error. However, investigating this approach lies outside the scope of our current work.

Participants wore Tobii Pro Glasses 3 from Tobii AB to capture $\vb*{g}_H$, which served as ground truth for our study. Those requiring vision correction were either allowed to wear contact lenses or selected suitable prescription lenses available with the Tobii Pro Glasses 3. Data from the built-in gyroscope in the glasses were also utilized for time synchronization with other devices.

\subsubsection{Orientation offset calibration.}
When wearing the sensors, there may be variations in the attachment angles. To address this issue, prior studies on full-body posture estimation \cite{Huang2018-dn,Yi2021-bt,Mollyn2023-gt} have employed the ``T-pose'' for calibration.
In this study, since we are only measuring the angles of the head and body, we instructed participants to face straight ahead for 5 seconds at the beginning of each session to calculate the orientation offset and perform calibration.
This procedure also facilitates calibration during actual system usage, helping to prevent positional discrepancies of the sensors with each fitting.

\subsubsection{Gyroscope drift compensation.}
The reliability of the relative orientation between the phone and headphone may be compromised due to potential drift in the gyroscopes of each sensor\ccite{Diao2013-xf}.
We chose not to employ a magnetometer to correct this drift, as it is susceptible to external magnetic disturbances\ccite{de-Vries2009-wz}.
To realize it, the xArbitraryCorrectedZVertical reference frame was used in the Swift CoreMotion API\ccite{Apple2024-pw} instead of xMagneticNorthZVertical to obtain the orientation values.

To address orientation drifts of the IMU, participants were instructed to face forward at both the beginning and end of each trial, where ideally, the $H_B$ should be the identity matrix $I$.
This setup allowed for the calculation of the drift amount at the end of each trial.
Assuming the drift amount is constant, we corrected the data to offset this drift in the analysis.
Specifically, let $H_{B,0}$ and $H_{B,T}$ represent the $H_B$ measured at the beginning and the ending of a session.
Assuming the head pose drifts at a constant angular velocity between these two time points, the drift of $H_B$ at time $t$ is represented as $H_{B,t}$. To correct for drift at each time point, we apply $H_{B,t}^{-1}$ to the measured $H_B$.

To evaluate the error due to drift and the effectiveness of the correction, we conducted a separate experiment using an optical motion capture system to verify the accuracy of the $H_B$ determined by the relative angle between an iPhone and AirPods Pro. This experiment included a total of 53 sessions with an average duration of 218 seconds each, involving nine participants. Of these, 18 sessions were conducted while sitting, 18 while standing, and 17 while walking, with participants instructed to move their heads in various directions during the sessions.

\fref{fig:drift_correction} shows the distribution of $H_B$ error of the headphone setup against the motion capture setup in the yaw direction, both before and after correction. Before the correction, the mean error was 11.97 degrees, but the correction reduced this error to an average of 3.03 degrees, which is sufficiently small. It should be noted that the drift correction assumes that the $H_B$ is exactly zero degrees at both the start and end of the trial. However, in reality, humans cannot perfectly align their head direction to an exact degree, and the average misalignment in head pose at the beginning and end was found to be 1.79 degrees. This reflects the limitations of drift correction, which is achievable by facing forward at the start and end of the trial.

Further on, the ground truth for the $H_B$ is measured using a phone and headphones, with drift correction applied as described above.

\subsection{Unconstrained Gaze Study}
\label{ssec:unconstrained_gaze_study}
\begin{figure}[t]
  \centering

  \includegraphics[width=\linewidth]{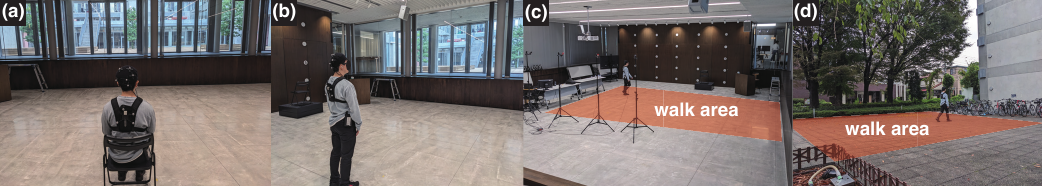}
  \caption{A participant looking freely while (a) sitting, (b) standing, walking inside the highlighted area, (c) indoors, and (d) outdoors while freely seeing objects. iPhone, AirPods Pro, and Tobii Glasses Pro were used to collect data during the session.}
  \label{fig:all_studies}
\end{figure}
We conducted an hour-long experiment, which obtained the Institutional Review Board (IRB) approval from the first author’s institution.
After obtaining informed consent, participants were compensated 1500 yen for their participation. %

Our study aimed to capture gaze movements naturally made by participants.
Participants were instructed to continuously look at stationary objects at least \m{3} away for five seconds each, switching to a different object every five seconds.
They were also encouraged to look at objects situated at various angles.
Participants were instructed to move their bodies, heads, and eyes as naturally as possible during the sessions.

As shown in \fref{fig:all_studies}, participants completed a total of twelve three-minute sessions, with two sessions for each of the three posture types: (a) sitting, (b) standing, and (c) (d) walking.
All sitting and standing sessions and one walking session were conducted indoors within a \m{5.5}$\times$\m{7.7} space with an exterior view, as highlighted in \fref{fig:all_studies} (c).
The second walking session was conducted outdoors within a \m{10.2} x \m{12.2} space, provided it was not raining, as shown in \fref{fig:all_studies} (d).
During the sitting and standing trials, participants remained at the center of the space, whereas in the walking trial, they were free to walk around within the designated area.
Different environments for the walking session were chosen to show the generalizability of the estimation models.
For the walking sessions, participants were requested to change directions smoothly without stopping or pivoting on the spot.

\section{Results}
\label{sec:results}
The experiment involved 13 participants recruited through a snowballing method, aged 21 to 37 years (mean: 25.5 years, standard deviation: 4.6 years).
Due to equipment malfunctions, a recording from one of the two walking sessions for a single participant was not properly captured. %
Data from the individual were included in the result section to analyze the distribution of head and gaze angles and their relationship and to train the model.
However, the data were excluded from the analysis of the model evaluation results.
The remaining 12 participants performed the second walking session outside.

\subsection{Distribution of Head Pose and Gaze Angles}
This section analyzes the range of angles and distribution of the $H_B$ and $\vb*{g}_H$ when users can look freely in any direction during our experiments.

\begin{figure}[t]
  \centering
  \includegraphics[width=0.9\linewidth]{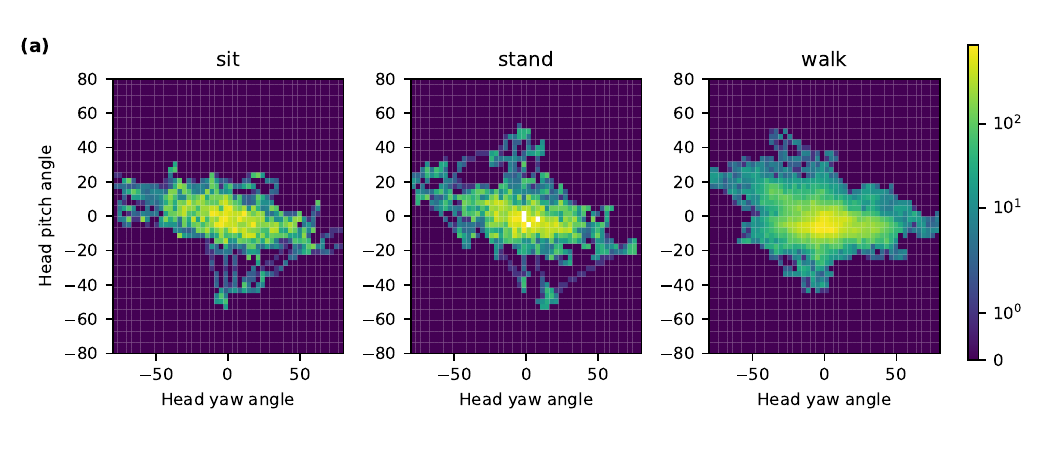}\\
  \vspace{-5pt}
  \includegraphics[width=0.9\linewidth]{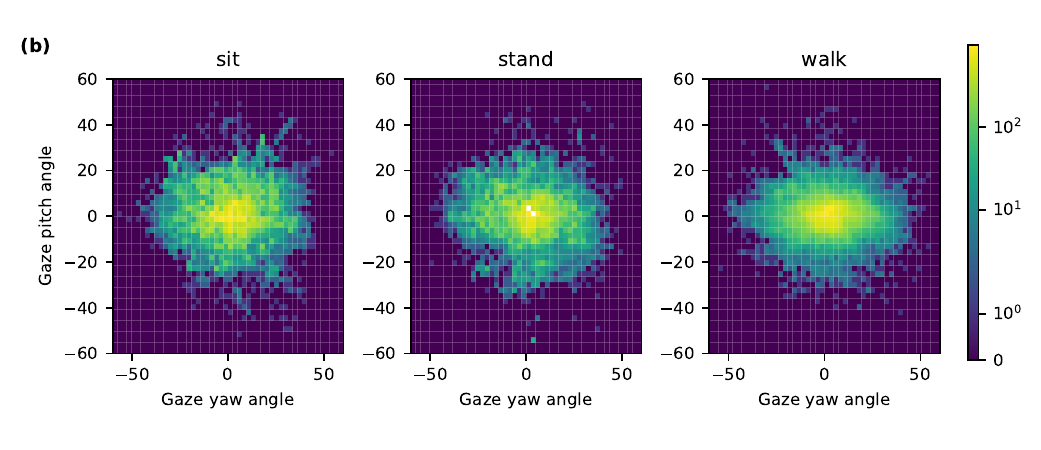}

  \caption{A two-dimensional histogram of the (a) head yaw and pitch angles and (b) gaze yaw and pitch angles for sitting, standing, and walking postures.}
  \label{fig:distribution}
\end{figure}
In \fref{fig:distribution} (a), two-dimensional histograms of $\vb*{H}_B$ are shown for sitting, standing, and walking postures.
The distribution of yaw angles primarily spanned from -40 to 40 degrees, and pitch angles mostly ranged from -20 to 20 degrees.
We observed that the spread in the yaw direction is more extensive compared to the pitch direction, and the distribution is slightly skewed towards the center.
Moreover, the distribution for walking was smoother than those for sitting and standing.

In \fref{fig:distribution} (b), two-dimensional histograms of $\vb*{g}_H$ for sitting, standing, and walking postures are presented.
The distribution of yaw angles primarily spanned from -30 to 30 degrees, and pitch angles mostly ranged from -20 to 20 degrees, which is inside the oculomotor range of humans: approximately $\pm$ 40 degrees along the yaw direction and slightly smaller along the pitch direction\ccite{Freedman2008-hs}.
Unlike $H_B$, the spread of distribution in the yaw and pitch directions for gaze angles appears to be more uniform.
Similarly to the distribution of $H_B$, there is a slight central bias in the $\vb*{g}_H$ distribution.

\subsection{Linear Relationship between the Head Pose and Gaze Angle}
\label{ssec:linear_relationship}
\begin{figure}[t]
  \centering
  \includegraphics[width=0.9\linewidth]{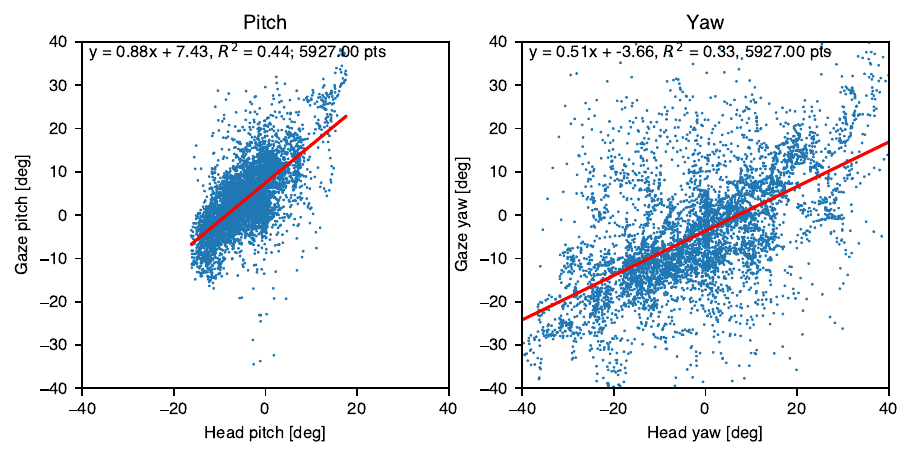}
  \caption{A scatter plot of the head and gaze angles for P2 during the walking session. The red line shows the line fitted with linear regression, the regression equation, the coefficient of determination, and the number of samples within each plot.}
  \label{fig:gazescatter}
\end{figure}
In this section, we analyze the relationship between $H_B$ and $\vb*{g}_H$ for the participants involved in this study.
The analysis used $H_B$ calculated from relative angles between an iPhone and AirPods, alongside $\vb*{g}_H$ data obtained from the eye tracker.
\fref{fig:gazescatter} illustrates a scatter plot showing the relationship between $H_B$ and $\vb*{g}_H$ during the walking session for P2, along with a linear regression line fitted to the data.
As shown in previous studies, there is a linear relationship between the angles of $H_B$ and $\vb*{g}_H$ (the coefficient of determination is 0.44 and 0.33 for pitch and yaw angles, respectively).

\begin{figure}[t]
  \centering
  \includegraphics[width=\linewidth]{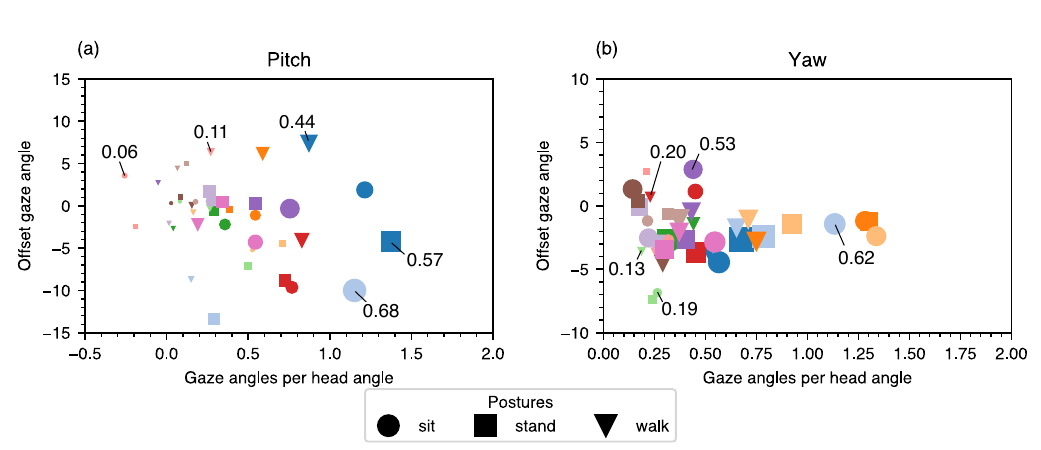}
  \caption{Scatter plot of regression coefficients between head pose ($H_B$) and gaze angles ($\vb*{g}_H$). (a) shows the pitch angle relationship, and (b) shows the yaw angle relationship. Different colors represent different participants, and the shapes shown in the legend represent the posture of the session. The size of the shapes corresponds to the coefficient of determination for the regression. The values pointed toward the shapes indicate the magnitude of the corresponding coefficients of determination. To ensure visibility, only a portion of the value is shown.}
  \label{fig:gazeregression}
\end{figure}

The same analysis was conducted for all participants across different postures: sitting, standing, and walking.
A graph is shown in \fref{fig:gazeregression} where regression coefficients are plotted on the x-axis and intercepts on the y-axis.
Different colors represent different participants, and the sizes of the markers indicate the coefficients of determination.
\fref{fig:gazeregression} (a) illustrates the relationships for pitch angles, while \fref{fig:gazeregression} (b) details the relationships for yaw angles.

In the sitting posture, the average values and variances for pitch and yaw were as follows: pitch-related gaze per head pose was 0.47 $\pm$ 0.41, and the offset gaze angle for pitch was -1.95 $\pm$ 4.04, while the yaw-related gaze per head pose was 0.56 $\pm$ 0.4 with a yaw offset gaze angle of -1.77 $\pm$ 2.44.
For the standing posture, the pitch-related gaze per head pose was 0.42 $\pm$ 0.37, pitch offset gaze angle was -2.52 $\pm$ 4.79, yaw-related gaze per head pose was 0.48 $\pm$ 0.33, and yaw offset gaze angle was -1.93 $\pm$ 2.32.
For the walking posture, the pitch-related gaze per head pose was 0.27 $\pm$ 0.29, pitch offset gaze angle was 0.55 $\pm$ 4.53, yaw-related gaze per head pose was 0.42 $\pm$ 0.18, and yaw offset gaze angle was -2.17 $\pm$ 1.46.

Further, to understand the dependency of gaze angles per head pose and offset gaze angle on posture, participants' coefficients by posture were calculated, and the average standard deviation was determined as follows: standard deviation of pitch-related gaze per head pose was 0.17, pitch offset was 2.29, yaw-related gaze per head pose was 0.1, and yaw offset was 1.29.

\subsection{Head Pose (Reference Frame: Body) Estimation Results}
\label{ssec:headposeestimation}

\begin{table*}[ht]
\scriptsize
\centering
\caption{Head pose error estimation in degrees with 95\% confidence intervals.}
\begin{tabular}{ll|lllll}
\toprule
                      Posture Type & Angle Type     & Center Bias   & Original     & Pr    & Pr+Po      & Pr+Po+Pe    \\
\midrule
 \multirow{2}{*}{sit} & yaw  & 18.73 ± 4.94  & 21.28 ± 3.79 & 18.48 ± 3.64 & 17.93 ± 3.19 & \textbf{16.22 ± 3.85} \\
                      & pitch& 7.37 ± 1.74   & 5.09 ± 1.34  & 4.92 ± 1.44  & 5.07 ± 1.5   & \textbf{4.9 ± 1.43}   \\
 \multirow{2}{*}{stand} & yaw & 16.5 ± 4.51   & 18.94 ± 3.35 & 18.04 ± 3.43 & 17.77 ± 3.45 & \textbf{15.87 ± 3.35} \\
                       & pitch & 7.69 ± 2.06   & 5.22 ± 1.38  & \textbf{5.09 ± 1.3}   & 5.37 ± 1.43  & 5.12 ± 1.29  \\
 \multirow{2}{*}{walk} & yaw  & 16.08 ± 3.2   & 12.55 ± 1.89 & 8.91 ± 1.67  & \textbf{8.02 ± 1.39}  & 8.11 ± 1.75  \\
                       & pitch & 7.73 ± 1.0    & 5.54 ± 1.69  & \textbf{5.28 ± 2.26}  & 5.46 ± 2.6   & 5.6 ± 2.61   \\
\bottomrule
\end{tabular}
\label{tab:headpose_est}
\end{table*}

Two 3-minute sessions were recorded for each of the three postures per participant.
Whether the first or second session was used for training was determined randomly and balanced.
The training data totaled 117 minutes, comprising three postures, one session from each of 13 participants, and 3 minutes for each session.
For model testing, the session not selected for training in each posture was used.
The test data amounted to 108 minutes, consisting of three postures, one session from each of 12 participants, and 3 minutes for each session.
Hyperparameters and number of training epochs were determined through a preliminary experiment using a separate dataset not included in this study, preventing overfitting to our evaluation data.

A center bias was established as a baseline, assuming participants generally face forward. This center bias was defined as the estimations made when both yaw and pitch angles were set to 0 degrees.

The ``Original'' refers to the raw data collected directly from the IMU sensors in the AirPods without additional preprocessing.
This data includes acceleration, angular velocity, and roll and pitch angles.
Notably, we excluded the yaw angle from our inputs because its frame of reference is based on global coordinates, which does not provide meaningful information for estimating $\vb*{g}_B$, $H_B$.
Including the yaw angle might also reduce the model's generalizability.

Various processing techniques were employed, including the original method, IMU Preprocessing (Pr), training posture-specific models (Po), and estimation based on peaks in gyroscope values (Pe). Detailed descriptions of these methodologies can be found in Sections \ref{ssec:processing} and \ref{ssec:train_techniques}.

\begin{figure}[t]
  \centering
  \includegraphics[width=\linewidth]{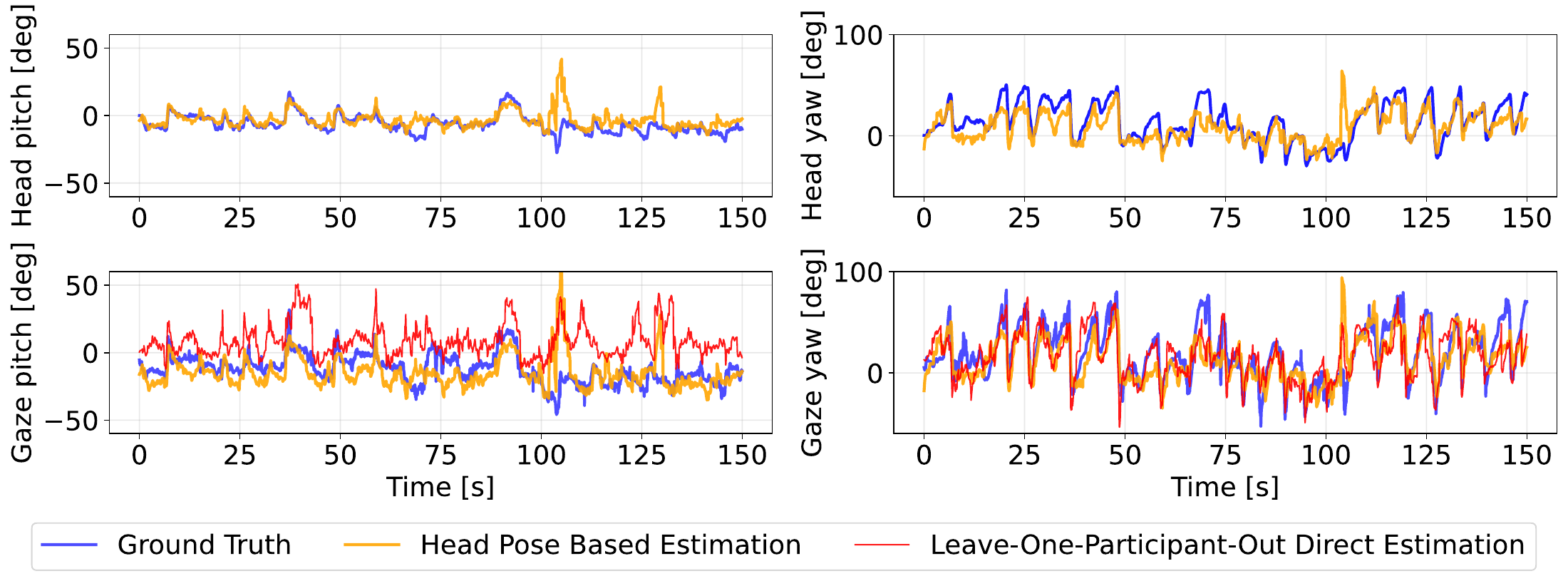}
  \caption{Example estimation results of $H_B$ and $\vb*{g}_B$ by the Head Pose-Based Gaze Estimation model, and $\vb*{g}_B$ by the Leave-One-Participant-Out Direct Gaze Estimation model for P9 during the walking session (test split).} %
  \label{fig:headpose_gaze_est_sample}
\end{figure}

\tref{tab:headpose_est} presents the mean estimation errors for $H_B$ along with their 95\% confidence intervals.
Compared to the center bias, significant improvements were observed in the results.
For yaw angle estimation, the error was lower for walking postures, whereas for pitch angle estimation, the error was lower in sitting and standing postures.
The IMU preprocessing (Pr) significantly reduced errors across all postures, while the enhancement based on peaks in gyroscope values (Pe) specifically reduced errors for stationary postures, such as sitting and standing.
The use of posture-specific models (Po) was effective for estimating yaw angles; however, it led to a deterioration in the estimation of pitch angles.
As an example, \fref{fig:headpose_gaze_est_sample} shows a graph comparing the estimated and true values of yaw and pitch angles during walking. The model generally follows the actual head pose well, with an error of 4.34 degrees for pitch and 9.89 degrees for yaw.  %

The models evaluated here to infer $H_B$ will be utilized in subsequent studies to estimate $\vb*{g}_B$.

\subsection{Gaze (Reference Frame: Body) Estimation Results}

In this section, we analyze the error of $\vb*{g}_B$ estimation using three different approaches:
\begin{itemize}

\item Head Pose-Based Gaze Estimation:
In this method, we first derive $\vb*{g}_H$ from $\vb*{H}_B$, using a proportional coefficient and bias. $\vb*{g}_B$, is then computed as the sum of $\vb*{g}_H$ and $\vb*{H}_B$. The coefficients for this derivation were obtained from measurements of the participant in a sitting posture during the train split session. We selected the sitting posture because these coefficients can be readily obtained using common phone-camera-based gaze estimation methods \ccite{Wood2014-or, Valliappan2020-ii, Cao2022-an} in practical deployment scenarios.

\item Leave-One-Participant-Out Direct Gaze Estimation: This approach involves estimating $\vb*{g}_B$ directly adding the ground truth $H_B$ and $\vb*{g}_H$ from all participants except the one being evaluated. This method represents another practical approach for deploying wearable technology, as discussed in the introduction, as it does not require gaze data from every user.

\end{itemize}

\tref{tab:all_head_attention_error} shows the posture-specific errors for the Head Pose-Based Gaze estimation of $\vb*{g}_B$.
For yaw angle estimation, the (Pr+Po+Pe) method yielded the smallest error across all postures.
For pitch angle estimation, the (Original) method was most accurate for sitting and walking, while the (Pr) method was best for standing; all methods outperformed the center bias.
The orange line in \fref{fig:headpose_gaze_est_sample} also presents an example of the estimated results for gaze angles using the Head Pose-Based Gaze Estimation model for participant P9, displaying both pitch and yaw angles alongside their respective ground truths. For the gaze angles, it can be observed that the model does not track the pitch angle closely, but it follows the yaw angle more smoothly.

\tref{tab:leave_direct_attention_error} shows the error for the Leave-One-Participant-Out Direct Gaze estimation of $\vb*{g}_B$.
The results for both yaw and pitch across all postures are worse than those from the head pose-based gaze estimation shown in Table \ref{tab:all_head_attention_error}.
For the yaw direction, the (Pr+Po+Pe) method performed best for sitting and standing, while the (Pr+Po) method was optimal for walking.
For the pitch direction, the center bias consistently yielded the best results across all postures.
The red line in \fref{fig:headpose_gaze_est_sample} illustrates an example of the estimated results for gaze angles using the Leave-one-participant-out Direct Gaze Estimation model for participant P9, showing both pitch and yaw angles alongside their respective ground truths. The error for the pitch angle is 21.0 degrees, indicating that it does not track closely, whereas the error for the yaw angle is 14.7 degrees, demonstrating that it follows the waveform agilely.

\begin{figure}[t]
  \centering
  \includegraphics[width=0.9\linewidth]{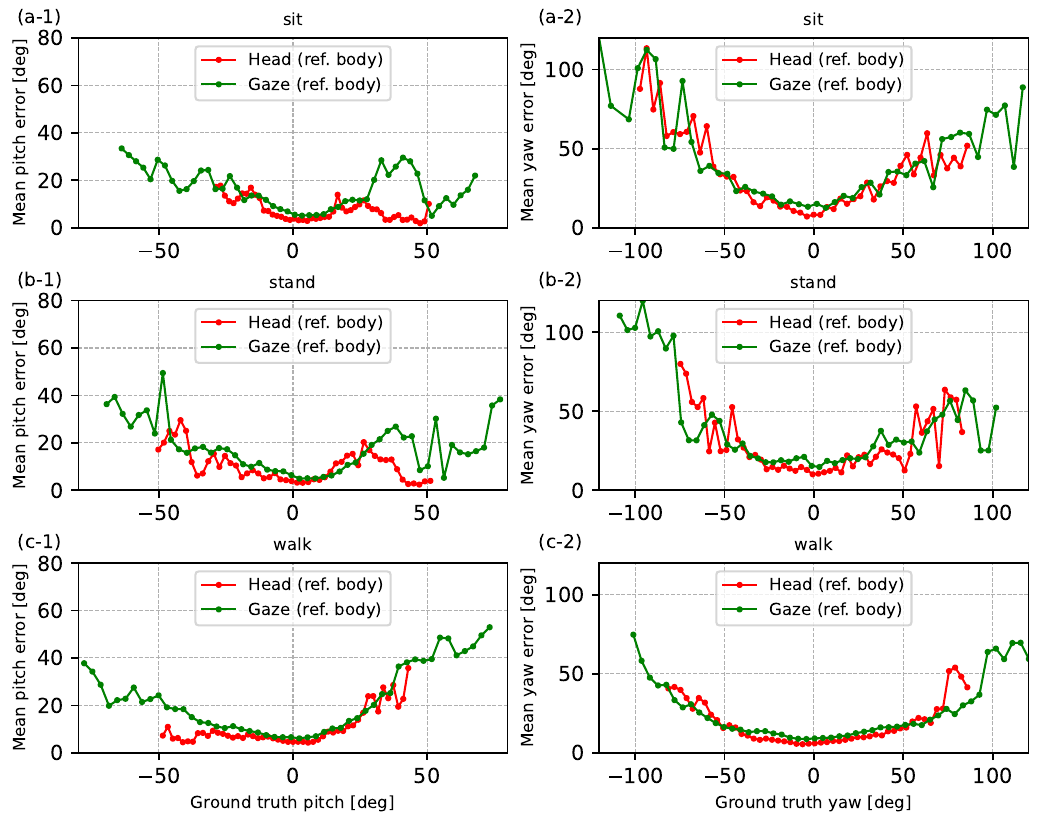}\\
  \caption{Line graphs showing the estimation error of gaze and head angles depending on the ground truth angle for (a) sit, (b) stand, and (c) walk postures for (1) pitch angles and (2) yaw angles.}
  \label{fig:error_distribution}
\end{figure}

\fref{fig:error_distribution} shows the distribution of the average error corresponding to the (Pr+Po+Pe) estimation results for Head (ref. body) from \tref{tab:headpose_est} and Gaze (ref. body) from \tref{tab:all_head_attention_error}.
Overall, the angular error tends to increase as the ground truth angle deviates from 0 degrees. During walking, for the estimation of gaze (ref. body) and head (ref. body), the error was kept below approximately 30 degrees for angles up to about 80 degrees.
However, the pitch estimation showed directional dependency, with larger errors observed for positive angles.
Based on this distribution analysis, in Section \ref{ssec:applications}, we discuss the n-input selection interface that can be implemented in practice.

\begin{table*}[ht]
\scriptsize
\centering
\caption{Head pose-based gaze estimation results (ref. body) in degrees with 95\% confidence intervals.}
\label{tab:all_head_attention_error}
\begin{tabular}{ll|lllll}
\toprule
            Posture Type & Angle Type & Center Bias   & Original      & Pr            & Pr+Po         & Pr+Po+Pe      \\
\midrule
\multirow{2}{*}{sit} & yaw        & 26.95 ± 4.76  & 31.62 ± 3.57  & 27.44 ± 3.29  & 26.41 ± 2.73  & \textbf{23.65 ± 3.49} \\
                     & pitch      & 10.48 ± 1.8   & \textbf{8.46 ± 1.31}   & 8.61 ± 1.54   & 8.92 ± 1.53   & 8.59 ± 1.33   \\
\multirow{2}{*}{stand} & yaw      & 24.27 ± 4.49  & 29.3 ± 4.49   & 27.02 ± 3.08  & 26.63 ± 3.49  & \textbf{23.29 ± 3.53} \\
                       & pitch    & 11.06 ± 2.05  & 9.04 ± 1.56   & \textbf{8.61 ± 1.48}   & 9.06 ± 1.7    & 8.79 ± 1.56   \\
\multirow{2}{*}{walk} & yaw       & 23.74 ± 3.47  & 18.84 ± 2.14  & 14.19 ± 1.63  & 13.3 ± 1.19   & \textbf{12.9 ± 1.37}  \\
                      & pitch     & 10.94 ± 1.19  & \textbf{9.09 ± 1.97}   & 9.67 ± 2.56   & 9.95 ± 3.02   & 10.2 ± 2.98   \\
\bottomrule
\end{tabular}
\end{table*}

\begin{table*}[ht]
\scriptsize
\centering
\caption{Leave-one-participant-out direct gaze estimation results (ref. body) with 95\% confidence intervals.}
\label{tab:leave_direct_attention_error}
\begin{tabular}{ll|lllll}
\toprule
            Posture Type & Angle Type & Center Bias   & Original      & Pr            & Pr+Po         & Pr+Po+Pe      \\
\midrule
\multirow{2}{*}{sit} & yaw        & 26.95 ± 4.76  & 30.72 ± 4.12  & 29.21 ± 4.34  & 29.3 ± 4.21   & \textbf{26.86 ± 4.55} \\
                     & pitch      & \textbf{10.48 ± 1.8}   & 12.12 ± 1.65  & 13.56 ± 2.85  & 12.13 ± 1.97  & 10.94 ± 1.69  \\
\multirow{2}{*}{stand} & yaw      & 24.27 ± 4.49  & 28.1 ± 3.52   & 27.99 ± 3.78  & 26.66 ± 3.29  & \textbf{23.38 ± 4.33} \\
                       & pitch    & \textbf{11.06 ± 2.05}  & 12.44 ± 2.44  & 12.74 ± 3.52  & 11.57 ± 2.59  & 11.25 ± 2.58  \\
\multirow{2}{*}{walk} & yaw       & 23.74 ± 3.47  & 24.03 ± 3.34  & 16.07 ± 1.7   & \textbf{15.62 ± 1.43}  & 15.79 ± 1.55  \\
                      & pitch     & \textbf{10.94 ± 1.19}  & 14.27 ± 3.32  & 15.17 ± 3.66  & 14.79 ± 2.93  & 14.79 ± 3.07  \\
\bottomrule
\end{tabular}
\end{table*}

\subsection{Comparison with Other IMU-based Pose Estimation Methods}

\begin{table*}[t]
\scriptsize
\caption{Comparison of HeadGaze with existing methods and a center bias approach.}
\label{tab:baseline_compare}
\centering
\begin{tabular}{l|rrrr|rr}
Metrics & \multicolumn{2}{c}{Yaw Error (deg)} & \multicolumn{2}{c|}{Pitch Error (deg)} & \# Param & MACs\\
Dataset & DIP-IMU\ccite{Huang2018-dn} & IMUPoser\ccite{Mollyn2023-gt} & DIP-IMU\ccite{Huang2018-dn} & IMUPoser\ccite{Mollyn2023-gt} &  & \\
\hline
MobilePoser\ccite{Xu2024-yn} & 11.83 & 8.60 & 10.31 & 8.72 & 6.67M & 837M \\
IMUPoser\ccite{Mollyn2023-gt} &14.18 & 11.28 & 11.60 & 11.86 & 10.7M & 1.34G\\
\textbf{HeadGaze} & \textbf{5.62} & \textbf{4.64} & \textbf{4.94} & \textbf{4.56} & 1.61M & 97.1M\\ \hline
Center Bias & 12.14 & 16.69 & 14.65 & 17.88 & \multicolumn{1}{c}{-} &  \multicolumn{1}{c}{-}

\end{tabular}
\end{table*}

\begin{figure}[t]
  \centering
  \includegraphics[width=\linewidth]{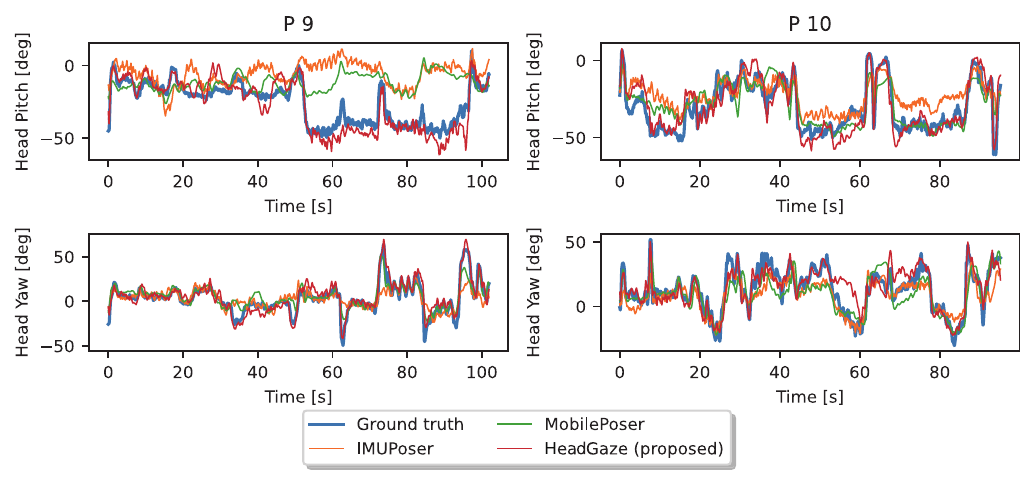}
  \caption{Comparison of head pose estimation results among different methods, including HeadGaze, IMUPoser, and MobilePoser, against the ground truth. The time-series data illustrate instances from the IMUPoser test set where participants P9 and P10 are walking.}
  \label{fig:compare_baseline}
\end{figure}

In this section, we compare the HeadGaze method with existing IMU-based posture estimation methods, concentrating on the error of $H_B$ estimation. We have chosen to focus on $H_B$ estimation, as previous work does not adequately address gaze estimation during walking. Specifically, we conduct comparisons with IMUPoser\ccite{Mollyn2023-gt} and MobilePoser\ccite{Xu2024-yn}. Given that these methods require full-body motion capture for their training, we employ the IMUPoser and DIP-IMU datasets, which provide the necessary comprehensive data for such assessments.

For IMUPoser\ccite{Mollyn2023-gt}, as a pretrained model was not available, we pretrained the model using the AMASS dataset \cite{Mahmood2019-xy}, followed by fine-tuning using both the DIP-IMU and IMUPoser datasets. We tested the resulting models using the test set corresponding to each dataset with IMUs placed on the head, both wrists, and both thighs. MobilePoser\ccite{Xu2024-yn} used a publicly available pretrained model \cite{Xu2024-yn}, which had been pretrained on the AMASS dataset and fine-tuned on the DIP-IMU and IMUPoser datasets.

$H_B$ was calculated as the relative pose between the spine3 and head joints of the SMPL model \cite{Pavlakos2019-vq}.
These results are summarized in \tref{tab:baseline_compare}. We defined a center bias as the estimation made when both Yaw and Pitch were set to 0 degrees. In most cases, previous studies achieved lower error than the center bias.
\fref{fig:compare_baseline} presents examples of the time-series data for $H_B$ obtained by each method compared to the ground truth. These examples are from the test set of IMUPoser, specifically during instances when P9 and P10 are walking. HeadGaze tends to follow the ground truth more closely than other methods, with the pitch angle for P9 being particularly well-tracked compared to the other approaches.

Therefore, our model can estimate $H_B$ with lower error and fewer parameters than existing posture estimation methods that use IMUs.

\subsection{Realtime Inference Performance}

When implementing this method on wearable devices, latency and power consumption during estimation are critical considerations. For evaluation, we converted the model developed in PyTorch to the ONNX format, a general-purpose format, and conducted tests using the ST Edge AI Developer Cloud \cite{STMicroelectronics2025-re}.
The ST Edge AI Developer Cloud allows for writing algorithms onto real embedded hardware in the cloud, executing them, and obtaining results and computation times.

On the STM32MP257F-EV1 \cite{STMicroelectronics2025-lo}, which typically consumes 200 mW, the processing was completed in 148.5 ms.
If calculations are performed only at the moments when 60 samples from a 25 fps data stream are accumulated, the average power consumption can be as low as 12.3 mW (calculated as 200 x 0.1485/(60/25)), with the worst-case latency estimated at 2.5 seconds.
When setting the worst-case latency to 500 ms, the average power consumption is estimated at around 60 mW (calculated as 200 x 0.1485/0.5).
Thus, the power consumption is significantly lower than the 7 W power consumption of commercially available eyeglass-type eye trackers \cite{Tobii-AB2023-xr} and can fit into the limited power budget of earables.

\section{Discussion}
\label{sec:discussion}
\subsection{Factors Affecting Gaze Estimation Error}

\subsubsection*{Impact of personalized head pose models}

This research explores gaze estimation within earable technology, seeking a deployment-friendly approach that does not rely on individual-specific gaze data from expensive eye trackers.
We tested a method that involves training head pose data individually and then applying proportionality coefficients to estimate the gaze angle from the head pose.
Our evaluation indicated that the head-pose-model-based method often achieved lower error than direct gaze estimation techniques that do not use user-specific data for estimating gaze pitch angles.
This finding underscores the potential of using trainable head pose models on the user side to enable interactive applications in earable devices that utilize gaze tracking.

\subsubsection*{Impact of the data preprocessing, training, and inference techniques}
\label{ssec:effects_of_processing}
As shown in Section \ref{ssec:headposeestimation}, IMU Preprocessing (Pr) decreased error across all postures and enhanced yaw and pitch head pose estimates. This enhancement is likely due to better alignment with gravity, effective extraction of features related to head motion, and frequency filtering that highlights important aspects of head movements, thereby improving the model's ability to generalize.
Furthermore, posture-specific models (Po) lowered the error of yaw estimates, indicating that yaw movement strongly depends on the specific posture.
The enhancement based on peaks in gyroscope values (Pe) appeared beneficial for stationary postures, such as sitting and standing. This technique could have helped mitigate erratic outputs in conditions of minimal head movement due to insufficient angular velocity and acceleration data.
Notably, for gaze estimation during walking with a single IMU, which was not achieved in prior research, our proposed techniques lowered the error of gaze estimation in the yaw direction for both head pose-based and direct gaze estimation methods.

\subsubsection*{Influence of user posture on gaze estimation}

The experimental results of this study indicate that the error of gaze estimation using head pose depends on the user’s posture.
Specifically, the yaw angle estimations, especially during walking, exhibited low error compared to the center bias due to the oscillatory movements of the body that provide contextual information about body orientation.
Moreover, the accuracy of the head pose estimations contributed to precise gaze direction measurements.

Regarding the pitch angle, the estimations were reliably successful across various situations, largely because the body remained parallel to the force of gravity.
This alignment enabled accurate estimation of the head pose using the direction of gravitational acceleration detected by the earbuds.
Interestingly, while the head poses estimation for the pitch remained precise in walking postures, the error of gazes estimated in this posture was higher compared to center bias results.
This discrepancy likely stems from the inherently lower values of center bias, making it challenging to outperform this baseline using head significantly pose data alone.
Despite challenges in walking conditions, these findings affirm the potential of using head pose for gaze estimation across various activities.

\subsection{Potential Applications of HeadGaze}
\label{ssec:applications}

Based on the error for each angle in \fref{fig:error_distribution}, we will discuss potential applications.

\begin{figure}[t]
  \centering
  \includegraphics[width=0.7\linewidth]{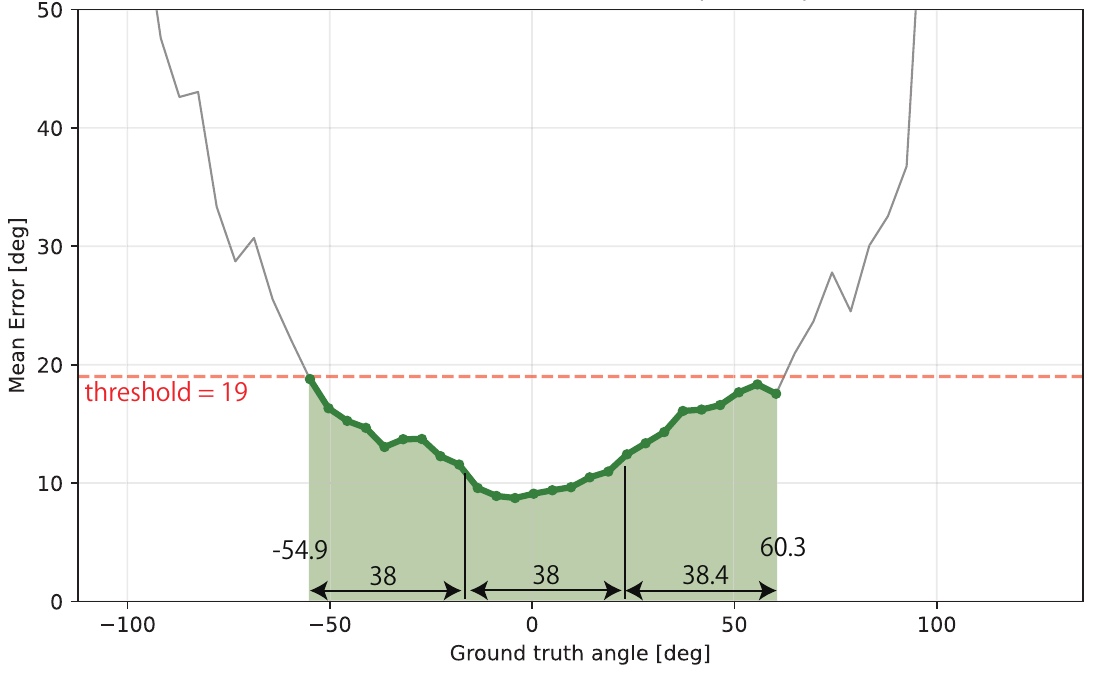}
  \caption{Error distribution of the yaw angle of $\vb*{g}_B$. If the threshold is set to 19 degrees, three regions of twice the threshold (38 degrees in this case) can be secured. This means that by looking at the center of each region, an input interface that can reliably select that region can be realized.}
  \label{fig:input_interface_angle_explain}
\end{figure}

When creating an interface that makes selections based on the direction looked at, we will consider how many choices the input interface can distinguish.
For example, \fref{fig:input_interface_angle_explain} shows the error distribution of the yaw angle of $\vb*{g}_B$.
If we set the threshold to 19 degrees, for instance, we can secure three regions twice the threshold (38 degrees in this case).
This means that by looking at the center of each region, an input interface that can reliably select that region can be realized.
Therefore, a 3-direction input interface can be achieved in the yaw direction.
Similarly, for the pitch angle, two regions can be created, enabling an input interface with a total of six choices.
\tref{tab:region_table} shows how many choices of input interface can be realized for both $H_B$ and $\vb*{g}_B$ with the corresponding angle range of the input interface.
We selected gaze relative to body ($\vb*{g}_B$) rather than relative to head because this reference frame is most appropriate for such discrete spatial selection interfaces during locomotion.
Zhou \textit{et al.} demonstrated that for eyes-free target acquisition during walking, users perform significantly better when targets are referenced to the torso rather than the head, as they rely on proprioception to localize targets relative to their body orientation~\cite{Zhou2020-jc}.
The table shows that gaze-based input (ref. body) while standing or sitting can only achieve a single choice, while walking allows for the greatest number of choices (six choices).
Head pose based input allowed the most directions (9 choices) when walking.

However, as shown in \fref{fig:error_distribution}, the error tends to increase to more than 10 degrees as the angle deviates from 0 degrees.
This makes it challenging to use the current level of error for precision-critical applications, such as reading analysis or cognitive load assessment.
Our method is best suited for discrete selection interfaces (e.g., 6-region selection) rather than continuous gaze tracking applications.

\begin{table}[t]
\scriptsize
\centering
\caption{Number of selectable regions for an input interface based on $H_B$ and $\vb*{g}_B$.}
\label{tab:region_table}
\begin{tabular}{lllccc}
\toprule
Mode & Posture & Angle Type & Angle range [deg] & Regions & Total Regions \\
\midrule
\multirow{6}{*}{$H_B$} & \multirow{2}{*}{walk} & yaw &  61.4  & 3 & \multirow{2}{*}{9}\\ %
                     &                       & pitch &  63.5  & 3 &       \\ %
\cmidrule{2-6}
                     & \multirow{2}{*}{stand} & yaw & N/A & 1 & \multirow{2}{*}{2}\\  %
                     &                        & pitch & 33.2 & 2 & \\ %
\cmidrule{2-6}
                     & \multirow{2}{*}{sit} & yaw & N/A & 1 & \multirow{2}{*}{3} \\ %
                     &                      & pitch  & 59.9 & 3 &                   \\ %

\midrule

\multirow{6}{*}{$\vb*{g}_B$} & \multirow{2}{*}{walk} & yaw & 115.2 & 3 & \multirow{2}{*}{6}  \\ %
                     &                       & pitch & 52.5 & 2 &                           \\ %
\cmidrule{2-6}
                     & \multirow{2}{*}{stand} & yaw & N/A& 1 & \multirow{2}{*}{1} \\ %
                     &                        & pitch & N/A & 1 &                  \\ %
\cmidrule{2-6}
                     & \multirow{2}{*}{sit} & yaw & N/A & 1 & \multirow{2}{*}{2}    \\ %
                     &                      & pitch & 126.4 & 2 &                    \\ %

\bottomrule
\end{tabular}
\end{table}

\section{Limitations and Future Work}
\label{sec:limitation}
\subsubsection*{Obtaining personalized head-to-gaze models with phones}

The coefficients of the head-to-gaze model vary from person to person, making it desirable to obtain a personalized head-to-gaze model for each individual. For practical implementation, accurately measuring the individual-specific head-to-gaze relationship during walking necessitates user-specific calibration, which can be challenging when relying on costly eye-tracking devices. However, when seated, image-based gaze estimation methods using accessible devices like smartphones or webcams \cite{Wood2014-or, Valliappan2020-ii, Cao2022-an} can be employed. These technologies effectively assess and calculate personal proportionality coefficients while users are seated, enabling the customized head-to-gaze model to be applied to other postures, such as standing and walking.

In fact, in this study, we developed a personalized linear head-to-gaze model using head pose and gaze angle data collected while participants were seated, which achieved low error in gaze estimation.
This approach provides a practical and cost-effective solution for personalizing gaze estimation, maintaining low error without requiring significant hardware investment.

\subsubsection*{Wider range of evaluation}
In this research, we conducted multiple sessions of gaze estimation evaluations spanning three minutes each, covering postures such as sitting, standing, and walking.
While this allowed us to assess the dependence of gaze estimation on posture, our focus was primarily on observing stationary objects.
Future studies should evaluate the method's performance when observing moving objects and expand the participant base to further test the robustness of the technique across diverse users.
This will help us understand how the proposed method performs under dynamic viewing conditions and ensure its efficacy and reliability in real-world applications.

\subsubsection*{Modeling non-linear head-gaze relationships}
As seen in \fref{fig:headpose_gaze_est_sample}, while the estimation of the yaw angle follows slowly, it fails to track saccades, which are rapid eye movements that occur when the gaze shifts between targets.
This is because the head movement occurs gradually, and the gaze estimation is derived by applying a proportionality coefficient to these slow movements.
Therefore, the estimation error significantly increases in scenarios where the head movement lags behind gaze movement or where only the gaze moves, showing no linear correlation between gaze and head movements.
To address this issue, it may be advantageous to adopt a non-linear model for the head-to-gaze relationship, such as utilizing an LSTM network, rather than relying on the linear models used in this study.
However, personalizing the model for gaze movements during walking could increase deployment barriers.
An alternative approach could involve personalizing the head-to-gaze model using gaze movement data collected while seated, potentially via a smartphone, and applying this personalized model to the gaze movements observed during walking.

\section{Conclusion}
\label{sec:conclusion}
Our objective was to estimate gaze direction using a single head-mounted IMU (for example, within an earphone), enabling the training of models without needing individual gaze data.
Collecting gaze data on the user side is challenging due to its sparse availability; however, we focused on the relatively more accessible head pose, as this can be easily gathered on the user side.

We developed a model to estimate head pose and conducted experiments in which participants were free to look around in various postures to evaluate its performance.
Utilizing a personalized head-to-gaze model measured while seated to derive gaze from head pose, our method estimated gaze (relative to the body) with errors of 12.9 degrees in yaw and 10.2 degrees in pitch (corresponding to 67.8~cm and 53.5~cm if the target is three meters away), which is sufficient for a six-region gaze-based selection interface.
The results also showed that head pose (relative to the body) could be estimated with errors of 8.11 degrees in yaw and 5.60 degrees in pitch while walking, which is sufficient for a nine-region head pose-based selection interface.

The key contribution of this study is demonstrating that even in wearables such as earables, which are typically worn continuously and require low power consumption, it is feasible to extend interactions using gaze estimation with just a single IMU without needing to collect individual gaze data with specialized equipment.
This approach can significantly enhance user interaction in wearable devices, providing a new avenue for focused object estimation, hands-free control, and personalization.

\section*{Acknowledgment}
Gemini 2.5 Pro was used to translate the manuscript from the draft Japanese version into an English manuscript. The text produced by Gemini was carefully proofread and edited by the authors to ensure that all information provided in the manuscript is scientifically and factually correct. Authors are solely responsible for the scientific claims made in the paper.

\bibliographystyle{IEEEtran}
\bibliography{IEEEabrv,paperpile_manual}

\begin{IEEEbiography}[{\includegraphics[width=1in,height=1.25in,clip,keepaspectratio]{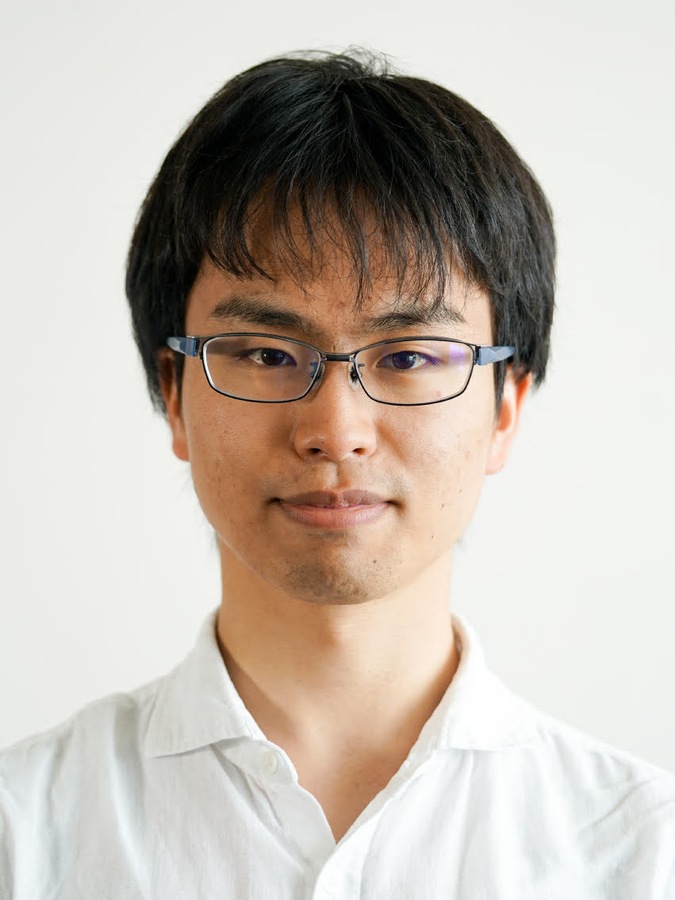}}]{Ken Takaki} received the B.E. degree and Ph.D. degree in Electrical and Electronic Engineering from The University of Tokyo, Tokyo, Japan, in 2019 and 2024, respectively.

He is currently a Project Assistant Professor with the Graduate School of Engineering, The University of Tokyo. His research interest includes improving the lives of people with hearing impairments. He is exploring new approaches for wearable devices, bone conduction, and speech processing.
\end{IEEEbiography}

\begin{IEEEbiography}[{\includegraphics[width=1in,height=1.25in,clip,keepaspectratio]{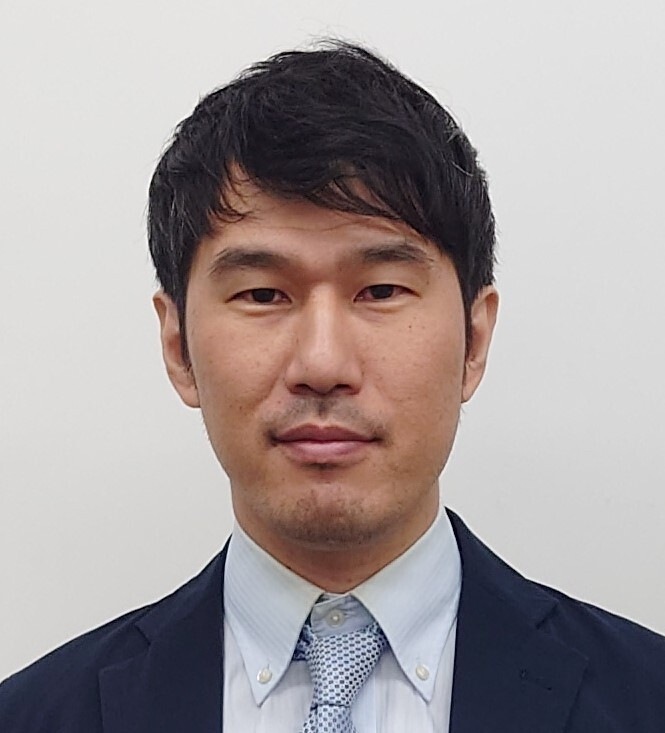}}]{Mitsuhiro Kamezaki} (M’09) received the B.S., M.S., and Dr. Eng. degrees in Mechanical Engineering from Waseda University, Tokyo, Japan, in 2005, 2007, and 2010, respectively. Currently, he is a Project Professor at the Graduate School of Engineering, The University of Tokyo, Tokyo, Japan.

From 2010 to 2013, he was a Research Associate with the Department of Modern Mechanical Engineering at Waseda University. From 2013 to 2018 and from 2019 to 2023, he was an Assistant Professor and Associate Professor at the Research Institute for Science and Engineering, Waseda University, respectively. His current research interests include interactive human-machine interfaces, intelligent mobile robots, human-aware interactive navigation, and operator support systems in operated-work machines. He is a member of the IEEE RAS, IEEE IES, SICE, RSJ, and JSME.

He received the ICROS Best Paper Award Finalist from the IEEE/RSJ IROS 2011, the SICE Young Author's Award Finalist from the 2013 SICE Annual Conference, the Young Investigation Excellence Award from RSJ in 2016, the Best Paper Award from the IEEE/ASME AIM 2016, and IEEE Robotics and Automation Letters Best Paper Award in 2022.
\end{IEEEbiography}

\begin{IEEEbiography}[{\includegraphics[width=1in,height=1.25in,clip,keepaspectratio]{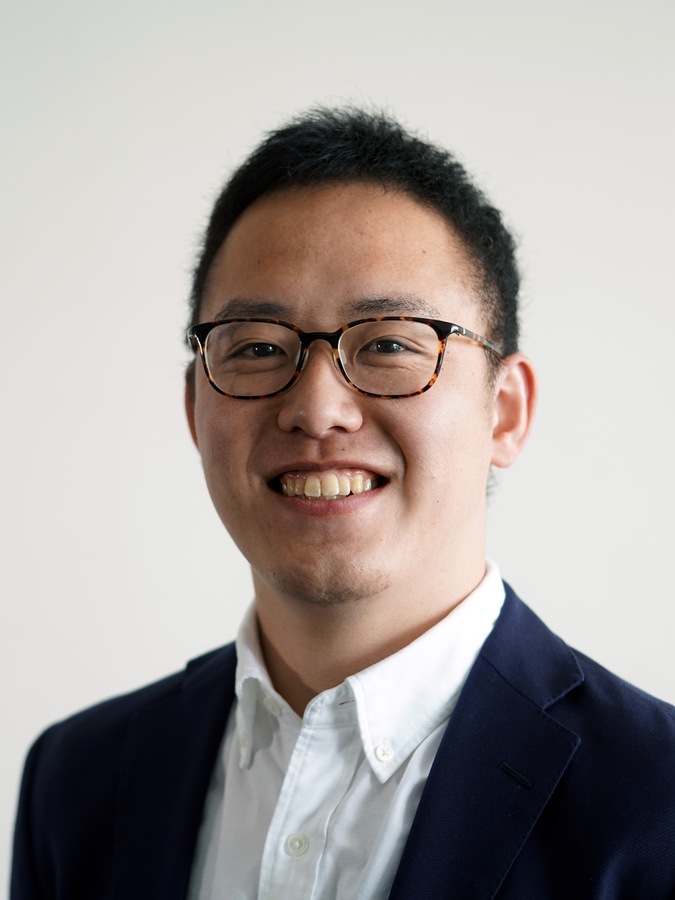}}]{Takuya Sasatani} (M’16) received the B.E. degree in Electrical and Electronic Engineering and the Ph.D. degree in Information Science and Technology from The University of Tokyo, Tokyo, Japan, in 2016 and 2021, respectively.

In 2017, he was a Lab Associate Researcher at Disney Research, Pittsburgh, PA, USA, and from 2022 to 2023, he served as a Postdoctoral Scholar and Visiting Assistant Project Scientist with the Department of Neurology at the University of California, Los Angeles (UCLA), CA, USA. He is currently an Assistant Professor in the Department of Electrical Engineering and Information Systems at The University of Tokyo. His research interests include wireless technologies, sensor systems, and neural engineering. In 2023, Dr. Sasatani was listed in Forbes 30 Under 30 Asia (Healthcare \& Science), and in 2021, he received the 11th JSPS Ikushi Prize. He is a member of ACM, IEICE, and IPSJ.
\end{IEEEbiography}

\begin{IEEEbiography}[{\includegraphics[width=1in,height=1.25in,clip,keepaspectratio]{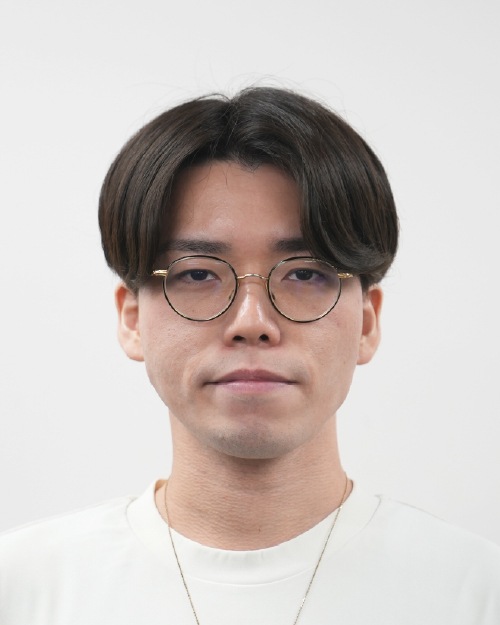}}]{Hiroaki Murakami} (Member, IEEE) received the B.E. degree in engineering from Hokkaido University, Sapporo, Japan, in 2016, and the M.S. and Ph.D. degrees in information science and technology from the same university in 2018 and 2021, respectively.

He is currently a Project Assistant Professor at the Graduate School of Engineering, The University of Tokyo, Tokyo, Japan. His research interests include ubiquitous computing and sensor networks, with a particular focus on indoor localization, mobile sensing, and smart environments. He is a member of the ACM and the IPSJ.

\end{IEEEbiography}

\begin{IEEEbiography}[{\includegraphics[width=1in,height=1.25in,clip,keepaspectratio]{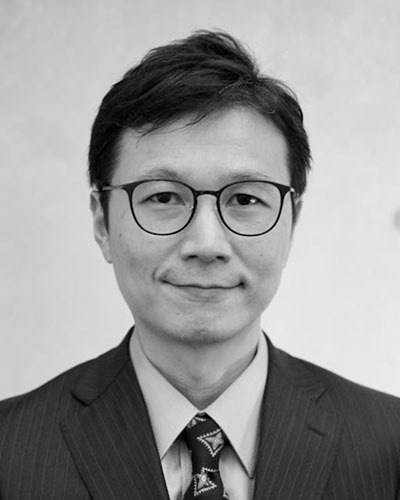}}]{Yoshihiro Kawahara} (M’02) received the B.E., M.E., and Ph.D. degrees in information communication engineering from The University of Tokyo in 2000, 2002, and 2005.

He joined The University of Tokyo in 2005 and is Professor of Electrical Engineering and Information Systems. His research spans energy-harvesting IoT devices, wireless power transfer, printable electronics, and ubiquitous computing. He was a Visiting Assistant Professor at Georgia Institute of Technology and the MIT Media Lab in 2011–2012. Dr. Kawahara received the Japan Society for the Promotion of Science Prize in 2019 and the 2024 MEXT Commendation for Science and Technology (Science and Technology Award, Research Category).
\end{IEEEbiography}

\end{document}